\documentclass[pdflatex,sn-mathphys-num]{sn-jnl}

\usepackage{graphicx}%
\usepackage{multirow}%
\usepackage{amsmath,amssymb,amsfonts}%
\usepackage{amsthm}%
\usepackage{mathrsfs}%
\usepackage[title]{appendix}%
\usepackage{xcolor}%
\usepackage{textcomp}%
\usepackage{manyfoot}%
\usepackage{booktabs}%
\usepackage{algorithm}%
\usepackage{algorithmicx}%
\usepackage{algpseudocode}%
\usepackage{listings}%
\usepackage[shortlabels]{enumitem}
\usepackage{longtable}
\usepackage{caption}
\theoremstyle{thmstyleone}%
\theoremstyle{thmstyletwo}%

\theoremstyle{thmstylethree}%

\newcommand{\daggercell}[1]{#1$^{\dagger}$}

\begin{document}

\title[Article Title]{A Comparative Study of Recommendation Algorithms
for E-commerce Under Data Sparsity
}


\author[1]{\fnm{Phuong-Giang} T. \sur{Vu}}

\author*[1]{\fnm{Hieu} T. \sur{Nguyen}}\email{hieutatnguyen@yahoo.com}

\author[2]{\fnm{Phuong} \sur{Le-Hong}}

\affil[1]{
\orgname{Vietnam National University}, \orgaddress{\street{334 Nguyen Trai}, \city{Hanoi}, \country{Vietnam}}}

\affil[2]{\orgdiv{College of Technology and Applied Sciences}, \orgname{Foreign Trade University}, \orgaddress{\street{91 Chua Lang}, \city{Hanoi},  \country{Vietnam}}}



\abstract{
Data sparsity is a major challenge for e-commerce recommender systems, particularly for users with short interaction histories and for long-tail items. 
Its effects on different algorithm families in implicit-feedback Top-$K$ ranking are not fully understood. 
We benchmark seven methods, namely the Vector Space Model (VSM), item-based $k$-nearest neighbors (ItemKNN), 
Bayesian Personalized Ranking matrix factorization (BPR-MF), Neural Matrix Factorization (NeuMF), 
Light Graph Convolution Network (LightGCN), Self-Attentive Sequential Recommendation (SASRec), and a Two-Tower model, 
against Random and Most Popular (MostPop) baselines on the Amazon Reviews'23 and H\&M Personalized Fashion Recommendations datasets. 
Controlled sparsification varies the average number of interactions per user (AIU) in the training data 
while the users, items, and test set stay fixed. 
We evaluate Recall and normalized discounted cumulative gain (nDCG) overall and by user activity, item popularity, and interaction imbalance. 
Most methods improve as data become denser, but by very different amounts. 
NeuMF, MostPop, and VSM perform relatively well on very sparse data yet improve slowly. 
At AIU 9 and above, SASRec and LightGCN are the most accurate; SASRec leads on dense data and remains above average on sparse data. 
NeuMF and SASRec do well for users with very short histories, whereas VSM and ItemKNN are more effective for long-tail items. 
Imbalanced item interactions can lower performance on less popular items. 
No algorithm is best in all conditions, so model selection should consider sparsity and the recommendation objective.
}




\maketitle

\section{Introduction}\label{sec1}

Recommender systems are a core component of modern e-commerce platforms: 
they select a small set of relevant items from a large catalog to support users' decisions \cite{ref01, ref02}. 
Their models are learned from user--item interactions such as views, clicks, and purchases. 
In practice, however, each user interacts with only a tiny fraction of the catalog, 
and many items receive almost no interactions, so interaction data are highly sparse. 
Data sparsity is a major factor that can degrade recommendation performance.
It limits what models can learn about preferences and weakens generalization.

Two mechanisms make sparsity especially acute in e-commerce. 
The first is cold start: new users and items continually arrive without enough history \cite{ref05}. 
The second is the long-tail distribution of interactions, in which a few popular items account for most interactions 
while the rest receive very few \cite{ref06}. 
Both are amplified in settings with large, fast-changing catalogs, such as multi-vendor marketplaces and dropshipping.

Although many recommendation algorithms exist \cite{ref04}, how they behave under different levels of sparsity 
in e-commerce is still not well understood. 
Earlier comparative studies \cite{ref07, ref16, ref18} considered only classical rating-prediction methods 
and did not focus on e-commerce data, whereas modern recommenders are typically trained for Top-$K$ ranking from implicit feedback. 
Recent surveys \cite{ref09, ref10, ref11} discuss sparsity qualitatively and report no comparative experiments, 
and the Top-$K$ study in \cite{ref19} touches on sparsity only through $k$-core filtering, 
which also changes the user and item sets. 
Practitioners therefore lack empirical guidance for choosing algorithms when data are sparse.

This paper addresses this gap with a controlled comparison of representative recommendation algorithms 
under varying sparsity on two e-commerce datasets. 
We vary the average number of interactions per user in the training data 
while keeping the users, items, and test set fixed, and we analyze results by user activity, 
item popularity, and the imbalance of item interactions. 
Specifically, we address four research questions (\textbf{RQs}):

\begin{enumerate}
\item \textbf{RQ1}: How does performance change as data sparsity increases or decreases, 
and which algorithms perform best on sparse and on dense data?
\item \textbf{RQ2}: Which algorithms are more effective for users with very short interaction histories, 
a condition related to user cold start?
\item \textbf{RQ3}: Which algorithms are more effective for long-tail items?
\item \textbf{RQ4}: How does imbalance in the distribution of interactions across items affect performance?
\end{enumerate}

The remainder of this paper is organized as follows. 
Section~\ref{sec2} reviews related work and identifies the research gap. 
Section~\ref{sec3} describes the datasets, the sparsification procedure, and the evaluation metrics. 
Section~\ref{sec4} presents the experimental setup and results. 
Section~\ref{sec5} concludes with limitations and future work.

\section{Related Work}\label{sec2}

Data sparsity has long been regarded as one of the main causes of performance degradation in recommender systems. 
Existing studies of its effect on recommendation quality can be divided into three main groups.

\medskip
\noindent\textbf{Literature Reviews.}
Several reviews have examined the data sparsity problem in depth. 
Recently, Gunathilaka et al. \cite{ref09} conducted a systematic review of methods for handling sparse rating data. 
They showed that sparsity negatively affects many aspects of a system, including user/item similarity calculations, 
the learning of latent factors, accuracy, coverage, scalability, and the transparency of recommendations. 
They classified the main remedies into two groups: estimating missing ratings from observed interactions, 
and enriching user or item profiles with auxiliary information.

Taking a broader view, Chen et al. \cite{ref11} studied the problem under the concept of data scarcity, 
which covers both a lack of interaction data and a lack of user and item attribute information. 
They organized a range of approaches for mitigating it, such as data augmentation, self-supervised learning, 
transfer learning, broad learning, and knowledge graphs.

Beyond these two focused reviews, many general surveys \cite{ref08, ref10, ref12, ref13, ref14, ref15} also list data sparsity 
among the challenges that recommender systems have not yet fully resolved.

These reviews show that insufficient data can directly limit what recommendation models are able to learn. 
However, they focus mainly on categorizing forms of data deficiency and methods for addressing them. 
Without direct quantitative experiments, they cannot show in detail how much each algorithm degrades at different levels of sparsity.

\medskip
\noindent\textbf{Comparisons on Datasets with Fixed Sparsity.}
To measure the practical effect of sparsity, some studies have compared algorithms on existing sparse datasets. 
Anwar et al. \cite{ref16} compared several classical collaborative filtering methods on the highly sparse FilmTrust dataset. KNNBaseline achieved the lowest error. 
The study provides evidence that collaborative filtering algorithms perform differently on sparse data. 
However, it used only one explicit-rating dataset with a fixed sparsity level and focused mainly on traditional methods. 
It therefore does not show how each algorithm's performance changes as sparsity varies.

To compare the effect of sparsity more directly, Sumithmon and Shajan \cite{ref17} analyzed a hybrid recommender on two datasets 
with different sparsity levels: MovieLens (94.29\%) and StackExchange (99.97\%). The advantage of the hybrid approach was 
more pronounced on the sparser StackExchange data, while its difference from interaction-only methods tended to narrow on the denser MovieLens data. 
The authors also observed differences between loss functions: Bayesian Personalized Ranking (BPR) 
tended to perform better in terms of the area under the curve (AUC), whereas Weighted Approximate-Rank Pairwise (WARP) loss 
performed better in terms of Precision@10. The main limitation is that the ``sparse" and ``dense" conditions are represented 
by two different datasets. Because these already differ in scale, application domain, and interaction distribution, 
the performance differences cannot be attributed to sparsity alone.

\medskip
\noindent\textbf{Comparisons under Controlled Sparsity Variation.}
To overcome this limitation, some studies have deliberately modified an original dataset to create different sparsity scenarios, 
with the aim of isolating the effect of sparsity from confounding factors.

Adomavicius and Zhang \cite{ref07} examined how three groups of explicit-feedback data characteristics, namely the rating space, 
the rating frequency distribution, and the rating value distribution, affect user-based collaborative filtering, 
item-based collaborative filtering, and matrix factorization. They drew subsamples with different characteristics 
and used linear regression to quantify the relationship between these characteristics and prediction accuracy. 
Rating density had a significant and fairly consistent effect on performance. The study is notable for building density 
into the experimental design rather than treating it as a fixed property of each dataset. However, as an early work, 
it considered only classical algorithms for rating prediction, which no longer reflects the focus on Top-K ranking in modern e-commerce.

Da Silva et al. \cite{ref18} studied the problem by constructing multiple scenarios from the MovieLens 100K dataset. 
They defined User-Specific Sparsity (USS) and Item-Specific Sparsity (ISS), and applied different thresholds to remove users 
or items whose sparsity exceeded the corresponding limit. In this way, they created interaction matrices with varying sparsity 
and evaluated Non-negative Matrix Factorization (NMF), Singular Value Decomposition (SVD), and a Stacked Autoencoder (SAE). 
Performance varied across scenarios, and the three algorithms responded differently as the composition of users and items changed. 
Like \cite{ref07}, this work is limited to explicit feedback and rating prediction. 

For Top-K recommendation, Zhao et al. \cite{ref19} considered how algorithms depend on sparsity. However, their main goal was to assess 
the impact of choices in the offline evaluation procedure, so sparsity was examined only as a secondary result. 
In their analysis of k-core filtering, which compared the original data with 5-core and 10-core versions across 12 algorithms and 8 datasets, 
filtering substantially changed the performance ranking of the models. However, k-core filtering not only reduces sparsity 
but also reduces the number of users and items and profoundly alters the original interaction distribution. 
The performance changes in \cite{ref19} therefore reflect several variables changing at once rather than sparsity alone.

Overall, prior studies have confirmed that sparsity affects recommendation performance and have made progress in quantifying this effect. 
However, most studies that address sparsity directly still rely on explicit feedback and are limited to certain families 
of traditional algorithms. Its effect on modern methods, such as sequential recommendation, has received little attention. 
In addition, many experiments are confounded by simultaneous changes in the user and item space (e.g., under k-core filtering) 
or by comparisons across different datasets.

This study focuses on Top-K recommendation with implicit feedback, now the standard setting in e-commerce. 
Representative algorithms from the main families are evaluated within a single experimental framework. 
Sparsity levels are created in a controlled manner by reducing the number of interactions in the training set to predefined levels, 
while keeping the user set, item set, and test set completely fixed. Beyond overall sparsity, 
we analyze how performance varies with user activity, item popularity, and imbalance of item interaction distribution. 
In doing so, we aim to clarify the sensitivity and robustness of modern recommendation algorithms as the interaction data available for learning decreases.

\section{Methodology}\label{sec3}

\subsection{Dataset Selection}\label{subsec31}

We selected datasets according to four criteria. First, each dataset had to contain user--item interactions, 
the core input for behavior-based recommendation methods. Second, it needed sufficient numbers of users, items, 
and interactions to support model training and evaluation after sparsification. 
Third, it had to include the fields required for a common experimental format: user identifier (\texttt{user\_id}), 
item identifier (\texttt{item\_id}), and interaction timestamp (\texttt{timestamp}). 
Fourth, to support content-based and hybrid methods, the dataset needed item metadata, 
such as product titles, categories, descriptions, brands, or other attributes.

We use two datasets:

\begin{enumerate}[label=\alph*), leftmargin=*]
    
\item \textbf{Amazon Reviews'23.}
We use the Baby Products and Grocery and Gourmet Food categories from Amazon Reviews'23~\cite{ref20}. 
We standardize the interaction data from both categories to include \texttt{user\_id}, \texttt{item\_id}, \texttt{rating}, and \texttt{timestamp}, 
then combine them into a single dataset. Ratings are converted to binary interaction indicators, 
representing the data as implicit rather than explicit feedback. 
We include interactions dated from January 1, 2010, through September 12, 2023. 
The resulting dataset contains 19,930,070 interactions, 9,495,092 users, and 812,245 items. 
Of the interactions, 14,024,330 are from Grocery and Gourmet Food and 5,905,740 are from Baby Products. 
Each record represents a user review of a product. The dataset also provides item metadata, 
including product name, price, brand, category, and descriptive information. 
We use these data to construct item-content features for content-based and hybrid methods.

\item\textbf{H\&M Personalized Fashion Recommendations.}
This fashion transaction dataset \cite{ref21} was released as part of the Kaggle competition of the same name. 
It includes customer purchase histories, customer metadata, and item metadata. We use transactions from March through September 2020. 
Before further preprocessing, this subset contains 8,185,912 interactions, 748,053 users, and 51,478 items. 
The transaction table records the transaction date (\texttt{t\_dat}), customer identifier, article identifier, price, and sales channel. 
The article table provides product information, including name, product type, product group, color, department, garment group, 
and a detailed description. We map \texttt{customer\_id}, \texttt{article\_id}, and \texttt{t\_dat} 
to \texttt{user\_id}, \texttt{item\_id}, and \texttt{timestamp}, respectively, and treat each transaction as a purchase interaction. 
Unlike Amazon Reviews'23, which primarily records product reviews, the H\&M dataset captures purchase behavior and provides 
detailed item metadata for the fashion domain.
\end{enumerate}

\subsection{Data Preparation and Construction of Experimental Sets}
\label{subsec32}

\begin{figure}[htbp]
\centering
\includegraphics[width=0.45\textwidth]{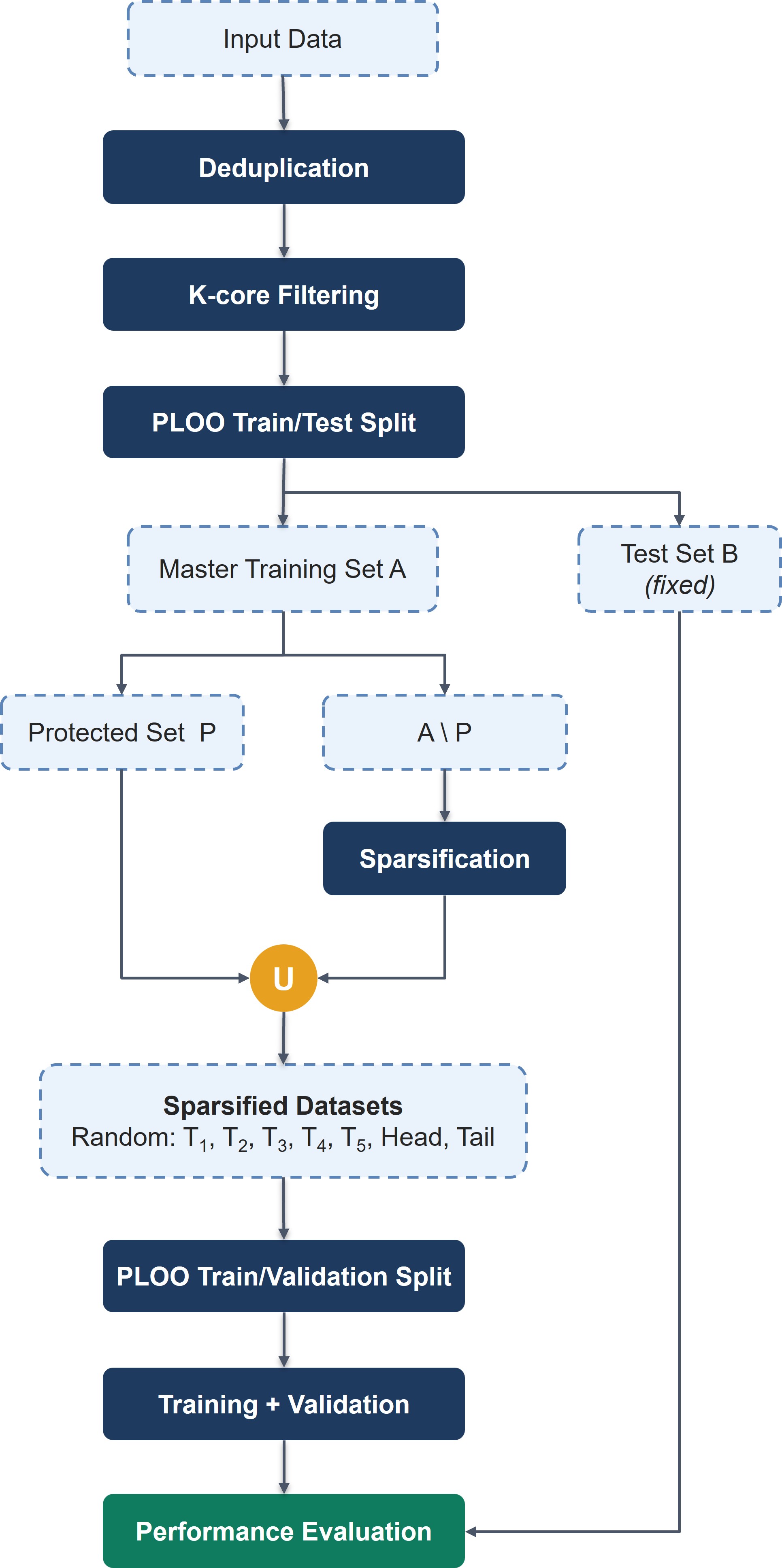}
\caption{Pipeline for data preprocessing, model training, and evaluation.}
\label{fig:datapipeline}
\end{figure}

We apply the same procedure to both datasets to build training sets with different sparsity levels and a common test set. 
As shown in Fig.~\ref{fig:datapipeline}, it has five main steps: deduplication, $k$-core filtering, 
construction of master training and test sets, controlled sparsification with a training/validation split, 
and generation of randomized versions.

\medskip
\noindent\textit{a) Deduplication.}
Each dataset is standardized to \texttt{user\_id}, \texttt{item\_id}, and \texttt{timestamp}. 
If a user--item pair appears more than once, we retain only one record, typically the most recent, 
because most open-source recommendation libraries used in this study do not model interaction frequency.

\medskip
\noindent\textit{b) $k$-core filtering.}
We then apply $k$-core filtering \cite{ref22}, which iteratively removes users and items with fewer than $k$ interactions 
until every remaining user and item has at least $k$. 
This creates a sufficiently dense base from which sparser training sets can be derived, 
which is essential for very sparse data such as Amazon. 
We use the same $k$ for users and items: $k=35$ for H\&M and $k=15$ for Amazon. 
H\&M then contains 636,374 interactions, 12,905 users, and 6,654 items; 
Amazon contains 437,008 interactions, 17,048 users, and 11,551 items.

\medskip
\noindent\textit{c) Master training and test sets.}
We split the filtered data into a master training set $A$ and a test set $B$ using a per-user, chronological 
Leave-One-Out (LOO) strategy \cite{ref23}: each user's most recent interaction is the candidate test interaction. 
Holding out at most one test interaction per user ensures that sequential models such as SASRec \cite{ref60} 
never use an earlier test interaction as input history for a later one.

\begin{figure}[htbp]
\centering
\includegraphics[width=0.5\textwidth]{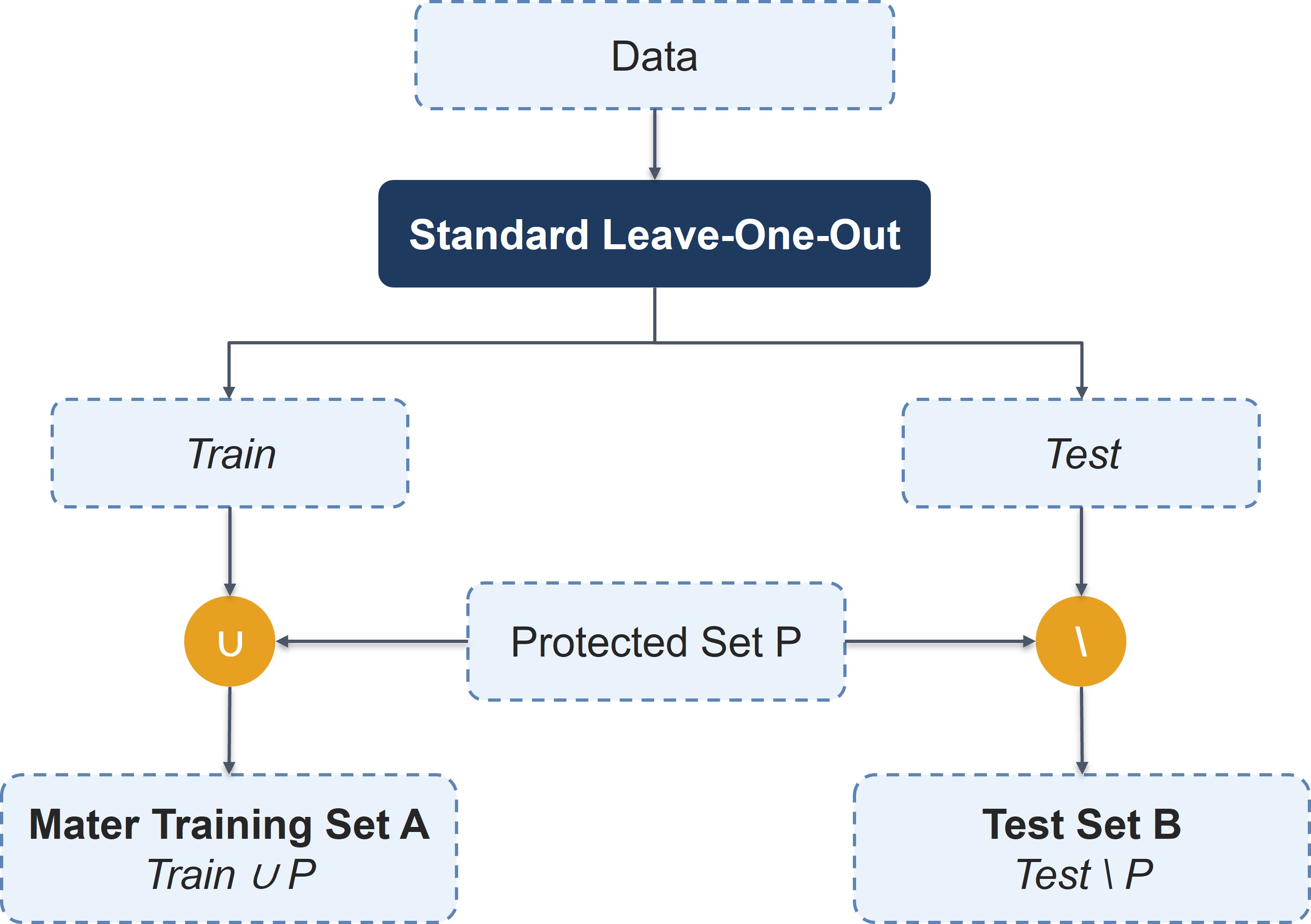}
\caption{Illustration of Protected Leave-One-Out (PLOO). 
When the method is used to split training and validation data, the test set in the figure is replaced by the validation set.}
\label{fig:PLOO}
\end{figure}

Many algorithms cannot score users or items absent from training, and a shared user and item space is necessary 
for consistent evaluation. We therefore require the user and item sets of $A$, and of every sparsified training set, 
to match those of the filtered data, with at least one interaction per user and item in each training set. 
To achieve this,  we adapt LOO to preserve user and item coverage. From the filtered data, 
we construct a protected set $P$ containing at least one interaction for every user and item. 
First, we add each user’s second-most-recent interaction to $P$. 
This preserves the most recent interaction as a candidate for testing while retaining information about the user’s 
recent preferences in the training data. 
If a user has only one interaction, that interaction is added to $P$. 
Next, for each item not yet represented in $P$, we add its earliest interaction.
We then assign each user’s most recent interaction to $B$ unless it belongs to $P$, in which case all of the user's interactions remain in $A$. 
Each user thus has at most one test interaction, and the chronological order of training and test interactions is preserved. 
We call this strategy Protected Leave-One-Out (PLOO), illustrated in Fig.~\ref{fig:PLOO}. 
The resulting test set $B$ contains 17,013 interactions for Amazon and 12,905 for H\&M, and it is kept fixed across all experiments.

\medskip
\noindent\textit{d) Controlled sparsification and validation split.}
We rebuild a protected set $P$ from $A$ using the same rule (21,486 interactions for Amazon, 15,686 for H\&M) 
and exclude it from sparsification. At each sparsity level, interactions are removed only from $A \setminus P$, 
and $P$ is then added back, so the user and item sets never change. 
Random removal yields five datasets, $T_1$ to $T_5$, of progressively increasing sparsity. 
Popularity-based removal yields \textit{Head} and \textit{Tail}, which have approximately the same AIU as $T_4$ 
but a more uniform and a more imbalanced item-interaction distribution, respectively (Section~\ref{subsec34}). 
Each sparsified dataset is then split into training and validation sets by per-user, chronological PLOO, 
rebuilding $P$ as above, so that each user has at most one validation interaction and every user and item remains in the training set. 
Set sizes are reported in Tables~\ref{tab:amazon_sparsification} and~\ref{tab:hm_sparsification}. 
Each model is trained and validated separately on each dataset and evaluated on the same test set $B$.

\medskip
\noindent\textit{e) Randomized data versions.}
Because sparsification involves random removal of interactions, we generate five independent versions of each dataset 
(Amazon and H\&M) with five different random seeds. 
Each version includes a master training set, a test set, and training and validation sets for every sparsity level.

\subsection{Measuring Data Sparsity}
\label{subsec33}

To support the planned analysis, every sparsified training set is quantified in terms of both its sparsity and the imbalance 
of its item interaction distribution.

\noindent\textbf{a) Overall sparsity.}
In much of the literature and in many software libraries~\cite{ref18}, recommendation-data sparsity is measured using Overall Sparsity (OS):
\begin{equation}
\mathrm{OS}
=
\left(
1 - \frac{|S|}{|U|\,|I|}
\right)\times 100\%,
\label{eq:overall_sparsity}
\end{equation}
where \(S\) is the set of observed user--item interactions, \(U\) is the set of users, \(I\) is the set of items, 
and \(|\cdot|\) denotes set cardinality.

For highly sparse datasets, OS is typically close to \(100\%\), which can make differences between datasets difficult to interpret. 
We therefore measure sparsity by the Average Interactions per User (AIU) or the Average Interactions per Item (AII):
\begin{equation}
\mathrm{AIU} = \frac{|S|}{|U|}
\quad \text{and} \quad
\mathrm{AII} = \frac{|S|}{|I|}.
\label{eq:aiu_aii}
\end{equation}
AIU is our primary measure of sparsity: lower AIU indicates sparser interaction data.

For fixed user and item sets, these measures are alternative representations of overall interaction density. Specifically, 
the matrix density $MD = 1 - OS/100$, AIU, and AII differ only by a constant scale factor.

\noindent\textbf{b) Item Gini coefficient.}
The Gini coefficient~\cite{ref24} measures the inequality of the interaction distribution across items. 
Let \(X = \{x_1,x_2,\ldots,x_n\}\), where \(x_i\) is the number of interactions for item \(i\), and \(n=|I|\). 
The coefficient is based on the relative mean absolute difference ~\cite{ref25}:
\begin{equation}
\mathrm{Gini}(X)
=
\frac{\sum_{i=1}^{n}\sum_{j=1}^{n}|x_i-x_j|}
     { 2n\sum_{i=1}^{n}x_i}.
\label{eq:gini}
\end{equation}
The coefficient ranges from 0 to 1. 
A value near 0 indicates that interactions are distributed relatively evenly across items; 
a value near 1 indicates that interactions are concentrated among a small number of items.

\subsection{Controlled Sparsification}
\label{subsec34}

We sparsify the master training set \(A\) to construct training sets with predefined target AIU levels. 
For a target level \(\mathrm{AIU}_{\mathrm{target}}\), the desired number of interactions in the final training set is
\(N_{\mathrm{target}} = \mathrm{AIU}_{\mathrm{target}}\,|U|.\)
Because the data are subsequently divided into training and validation sets, the number of interactions to retain from \(A\), 
denoted \(n_{\mathrm{keep}}\), must also account for validation interactions. Under ordinary per-user Leave-One-Out, 
the number of validation interactions is typically \(|U|\), giving the approximation
\(n_{\mathrm{keep}} \approx N_{\mathrm{target}} + |U|. \)
The approximate fraction of \(A\) to retain is therefore
\begin{equation}
\mathrm{keep\_frac}
=
\frac{n_{\mathrm{keep}}}{|A|}
\approx
\frac{(\mathrm{AIU}_{\mathrm{target}}+1)\,|U|}{|A|}.
\label{eq:keep_fraction}
\end{equation}

The sparsification procedures use \(n_{\mathrm{keep}}\) and \(\mathrm{keep\_frac}\) to determine how many interactions to retain. 
Under Protected Leave-One-Out (PLOO), however, some users may not have a validation interaction after the protected set is separated 
and the data are sparsified. Consequently, the realized AIU may differ slightly from its target. 
We therefore recompute and report AIU using the final training set.

Using eq.(\ref{eq:keep_fraction}), we determine dataset-specific \(\mathrm{keep\_frac}\) values for Amazon and H\&M to produce training 
sets with comparable AIU, thereby enabling comparisons of algorithm performance across the datasets.
The realized AIU values are reported in Tables~\ref{tab:amazon_sparsification} and~\ref{tab:hm_sparsification}.

We use two sparsification strategies: random removal and popularity-based removal. 
As described in Section \ref{subsec32}, interactions are removed only from \(A\setminus P\), where \(P\) is the protected set. 
Thus, the number of interactions retained from \(A\setminus P\) is \(n_{\mathrm{keep}}-|P|\).

\noindent\textbf{a) Random removal.}
For each target retention fraction, we randomly sample \(n_{\mathrm{keep}}-|P|\) interactions from \(A\setminus P\) 
and discard the remaining interactions. Sampling is performed using a fixed random seed for reproducibility. 
The resulting datasets are denoted \(T_1,T_2,T_3,T_4,\) and \(T_5\), ordered by decreasing AIU. 
These datasets serve as the baseline scenarios for examining the general effect of sparsity on recommendation performance.

\noindent\textbf{b) Popularity-based removal.}
To construct a dataset with a more balanced item-interaction distribution, we use head-based removal \textit{Head}, 
which removes interactions from the most-interacted items, starting with the most popular items, until the target retention level is reached. 
Conversely, to construct a dataset with a more imbalanced distribution, we use tail-based removal \textit{Tail}, 
which removes interactions from the least-interacted items, starting with the least popular items, until the target retention level is reached.

We choose the \(\mathrm{keep\_frac}\) values for \textit{Head} and \textit{Tail} so that both datasets have approximately the same AIU 
as \(T_4\) for each source dataset, while producing different item-interaction distributions. 
This design allows us to examine the effect of interaction imbalance on algorithm performance at approximately the same overall sparsity.

Due to random sparsification, the sizes of the resulting training and validation sets, as well as their sparsity measures, 
vary slightly across the five randomized data versions. However, the relative standard deviations of these statistics do not exceed (1\%). 
Tables~\ref{tab:amazon_sparsification} and~\ref{tab:hm_sparsification} report the mean values across the five versions.

\begin{table}[htbp]
    \centering
    \caption{Sparsification results for the Amazon training sets. For all of them: $|U| = 17,048$,  $|I| = 11,551$, $|B| = 17,013$, $|P| = 21,486$.}
    \label{tab:amazon_sparsification}
        \begin{tabular}{ccccccccc}
            \toprule
            Training 
            & AIU
            & Interactions 
            & $n_{train}$ 
            & $n_{validation}$
            & OS (\%)
            & AIU
            & AII
            & Item \\
            Set
            & target
            & ($\times 10^3$)
            & ($\times 10^3$)
            & ($\times 10^3$)
            & 
            & 
            & 
            & Gini \\
            \midrule
            $T_1$ & 24 & 420 & 403 & 17 & 99.795 & 23.6 & 34.9 & 0.409 \\
            $T_2$ & 15 & 273 & 256 & 17 & 99.870 & 15.0 & 22.2 & 0.414 \\
            $T_3$ &  9 & 168 & 151 & 17 & 99.923 &  8.9 & 13.1 & 0.420 \\
            $T_4$ &  4 &  84 &  68 & 16 & 99.965 &  4.0 &  5.9 & 0.430 \\
            $T_5$ &  2 &  42 &  31 & 11 & 99.984 &  1.8 &  2.7 & 0.407 \\
            Head         &  4 &  84 &  68 & 16 & 99.965 &  4.0 &  5.9 & 0.085 \\
            Tail         &  4 &  80 &  68 & 11 & 99.965 &  4.0 &  5.9 & 0.816 \\
            \bottomrule
        \end{tabular}%
\end{table}

\begin{table}[htbp]
    \centering
    \caption{Sparsification results for the H\&M training sets. For all of them: $|U| = 12,905$,  $|I| = 6,654 $, $|B| = 12,905$, $|P| = 15,686$.}
    \label{tab:hm_sparsification}
        \begin{tabular}{ccccccccc}
            \toprule
            Training 
            & AIU
            & Interactions 
            & $n_{train}$ 
            & $n_{validation}$
            & OS (\%)
            & AIU
            & AII
            & Item \\
            Set
            & target
            & ($\times 10^3$)
            & ($\times 10^3$)
            & ($\times 10^3$)
            & 
            & 
            & 
            & Gini \\
            \midrule
            $T_1$ & 24 & 324 & 311 & 13 & 99.637 & 24.1 & 46.8 & 0.360 \\
            $T_2$ & 15 & 206 & 193 & 13 & 99.775 & 14.9 & 29.0 & 0.364 \\
            $T_3$ &  9 & 125 & 112 & 13 & 99.870 &  8.7 & 16.8 & 0.371 \\
            $T_4$ &  4 &  62 &  50 & 12 & 99.942 &  3.9 &  7.5 & 0.384 \\
            $T_5$ &  2 &  31 &  22 &  9 & 99.974 &  1.7 &  3.3 & 0.376 \\
            Head         &  4 &  62 &  50 & 12 & 99.942 &  3.9 &  7.5 & 0.079 \\
            Tail         &  4 &  62 &  52 & 10 & 99.939 &  4.0 &  7.8 & 0.858 \\
            \bottomrule
        \end{tabular}%
\end{table}

\subsection{Performance Metrics}
\label{subsec:performance_metrics}

\paragraph{Overall accuracy.}
We measure recommendation accuracy using Recall@\(K\) and normalized discounted cumulative gain (nDCG@\(K\))~\cite{ref27}. 
Both metrics are computed for each user and then averaged across evaluable users, defined as users with at least one relevant test item.

For a user \(u\), let \(\mathrm{Rec}_u^K\) denote the list of the top-\(K\) recommended items, and let \(\mathrm{Rel}_u\) denote 
the set of items with which the user interacted in the test set. Recall@\(K\) is the proportion of relevant items retrieved in the recommendation list:
\begin{equation}
\mathrm{Recall}_u@K
=
\frac{\left|\mathrm{Rel}_u \cap \mathrm{Rec}_u^K\right|}
     {\left|\mathrm{Rel}_u\right|}.
\label{eq:recall}
\end{equation}

The nDCG@\(K\) metric accounts for both the number of relevant items retrieved and their positions in the recommendation list:
\begin{equation}
\mathrm{nDCG}_u@K
=
\frac{\mathrm{DCG}_u@K}{\mathrm{IDCG}_u@K},
\label{eq:ndcg}
\end{equation}
where
\begin{equation}
\mathrm{DCG}_u@K
=
\sum_{j=1}^{K}
\frac{\mathrm{rel}_u(j)}{\log_2(j+1)}
\quad\text{and}\quad
\mathrm{IDCG}_u@K
=
\sum_{j=1}^{\min(K,|\mathrm{Rel}_u|)}
\frac{1}{\log_2(j+1)}.
\label{eq:dcg_idcg}
\end{equation}
Here, \(\mathrm{rel}_u(j)\) equals 1 if the item at rank \(j\) in \(\mathrm{Rec}_u^K\) belongs to \(\mathrm{Rel}_u\), and 0 otherwise. 
We compute both metrics at \(K \in \{20,50\}\). We use \(K=20\) as the primary threshold for comparing algorithms, sparsity levels, and sparsification strategies.

\paragraph{Accuracy by user and item group.}
In addition to measuring accuracy across all evaluable users and items, we compute Recall@\(K\) and nDCG@\(K\) separately for user and item groups 
defined by interaction counts in the training set. This analysis compares performance for users with different activity levels and for items 
with different popularity levels.

Let \(U_{m\text{--}n}\), where \(m \leq n\), denote the group of users with between \(m\) and \(n\) training interactions, inclusive. 
Similarly, let \(\mathrm{Pop}_{m\text{--}n}\) denote the group of items with between \(m\) and \(n\) training interactions. 
We use \(U_m\) to denote \(U_{m\text{--}m}\), the group of users with exactly \(m\) interactions, and \(U_{m+}\) to denote \(U_{m\text{--}\infty}\), 
the group of users with at least \(m\) interactions. These groups are defined separately for each sparsified training set; consequently, 
group membership may change across sparsity levels. 

Accuracy metrics for a user group are averaged over the evaluable users in that group.

To measure accuracy for a given item group \(\mathrm{Pop}\), we restrict each user's relevant-item set to items in that group:
\begin{equation}
\mathrm{Rel}_u^{(\mathrm{Pop})}
=
\mathrm{Rel}_u \cap \mathrm{Pop}.
\label{eq:relevant_items_pop}
\end{equation}
We use \(\mathrm{Rel}_u^{(\mathrm{Pop})}\) in place of \(\mathrm{Rel}_u\) when computing Recall@\(K\) and nDCG@\(K\) 
using Eqs.~\eqref{eq:recall}--\eqref{eq:dcg_idcg}. The resulting metrics are averaged over users for whom
\(\left|\mathrm{Rel}_u^{(\mathrm{Pop})}\right|>0\).

In our experiments, we compare algorithm performance across user-activity groups \(U_1\), \(U_{2\text{--}5}\), \(U_{6\text{--}10}\), \(U_{11\text{--}20}\), 
and \(U_{21+}\), and item-popularity groups 
\(\mathrm{Pop}_1\), \(\mathrm{Pop}_{2\text{--}5}\), \(\mathrm{Pop}_{6\text{--}10}\), \(\mathrm{Pop}_{11\text{--}20}\), and \(\mathrm{Pop}_{21+}\). 
To ensure that each group has sufficient representation, we report results only for groups that account for more than \(0.5\%\) of all test interactions.


\paragraph{Rank aggregation using the Borda count.}
To summarize comparisons across multiple experimental conditions, we use the Borda count, 
a rank-aggregation method based on the relative positions of alternatives in a ranking~\cite{ref30}. 
For each sparsity level, we rank the \(N\) algorithms from highest to lowest according to their nDCG@20 values. 
The highest-ranked algorithm receives \(N-1\) points, the second-ranked algorithm receives \(N-2\) points, and so on, 
with the lowest-ranked algorithm receiving 0 points. For a tie, each tied algorithm receives the average of the points assigned to the tied ranks.

We calculate Borda scores separately for the Amazon and H\&M datasets, 
then average each algorithm's scores across the two datasets to obtain its overall score. 
A higher Borda score indicates a stronger relative ranking across the experimental conditions considered.

\section{Experiments}\label{sec4}

\subsection{Algorithms Evaluated}

We evaluate seven recommendation algorithms representing major method families:

\begin{itemize}
    \item \textbf{VSM}~\cite{ref62}: content-based filtering;
    \item \textbf{ItemKNN}~\cite{ref44}: neighborhood-based methods;
    \item \textbf{BPR-MF}~\cite{ref47}: matrix factorization;
    \item \textbf{NeuMF}~\cite{ref23}: neural recommendation models;
    \item \textbf{LightGCN}~\cite{ref66}: graph neural networks;
    \item \textbf{SASRec}~\cite{ref60}: sequential recommendation models; and
    \item \textbf{Two-Tower}~\cite{ref35}: a hybrid model based on feature combination.
\end{itemize}

We also evaluate two baselines. \textbf{Random} recommends items at random, whereas \textbf{MostPop} 
recommends items according to their popularity in the training set~\cite{ref08}. 
These baselines provide reference points, particularly under high-sparsity conditions.

\subsection{Implementation and Evaluation Setup}

VSM is implemented with Elliot~\cite{ref31}; ItemKNN, BPR-MF, NeuMF, LightGCN, SASRec, Random, and MostPop with RecBole~\cite{ref32}; 
and Two-Tower with LibRecommender~\cite{ref33}. All models use the same training, validation, and test sets for each configuration. 
To compute all metrics consistently, we evaluate every model in RecBole: recommendation lists from VSM and Two-Tower 
are exported and passed to RecBole, whose source code we modified to report metrics by user group ($U_{xx}$) and item group ($\mathrm{Pop}_{xx}$). 
Because Elliot and LibRecommender, unlike RecBole, do not mask validation items, 
we retrieve the top $K+1$ items per user, remove any validation item, and keep the highest-scoring $K$ remaining items.

SASRec is trained only on the training set. At test time it uses the user's interactions preceding the test interaction, 
which may include the validation interaction but nothing from the test set. This input sequence is reconstructed at every sparsity level 
to exclude interactions that are removed during sparsification.

VSM and Two-Tower use item text as side information: \texttt{prod\_name} and \texttt{detail\_desc} for H\&M, 
and \texttt{title} and \texttt{description} for Amazon, concatenated into one string per item. 
VSM maps words to feature identifiers with Scikit-learn's \texttt{CountVectorizer} and builds a TF--IDF representation in Elliot. 
Two-Tower uses \texttt{TfidfVectorizer} followed by \texttt{TruncatedSVD} to obtain 64-dimensional item vectors; 
no user side information other than user IDs is used.

Iteratively trained models (BPR-MF, NeuMF, LightGCN, SASRec, and Two-Tower) run for at most 100 epochs, 
with validation nDCG@20 for model selection and early stopping with a patience of 10 epochs. Random seeds are fixed. 
Hyperparameters were tuned with a limited grid over key parameters (learning rate, embedding size, and important model-specific settings) 
at the highest AIU level, and the best configuration was then used at all sparsity levels on both datasets (Table~\ref{tab:configs}). 
The experiments ran on Kaggle with an NVIDIA Tesla T4 GPU. 
The code is publicly available at \url{https://github.com/phuonggiant161/recsys-pipeline}.

\begin{table}[htbp]
\centering
\caption{Algorithm configurations.}
\label{tab:configs}
\small
\begin{tabular}{lp{0.75\textwidth}}
\toprule
Model & Main settings \\
\midrule
ItemKNN & $k=40$ neighbors, shrinkage 0 \\
VSM & TF--IDF over item text (Elliot) \\
BPR-MF & embedding 256, learning rate 0.001, batch size 2048 \\
NeuMF & MF and MLP embeddings 128; MLP layers 128--64--32; dropout 0.1; learning rate 0.0005; batch size 2048 \\
LightGCN & embedding 256, 3 propagation layers, learning rate 0.001, batch size 2048 \\
SASRec & embedding 64, feed-forward size 256, 2 self-attention blocks with 2 heads, dropout 0.2, 
history of up to 50 items (dummy item \texttt{FAKE\_ITEM} if empty), cross-entropy loss, learning rate 0.001, batch size 4096 \\
Two-Tower & combined embedding 128, hidden layers 128--64--32, softmax loss with learned temperature (library value $-0.1$), 
normalized embeddings (\texttt{norm\_embed=True}), learning rate 0.001, batch size 2048 \\
\bottomrule
\end{tabular}
\end{table}

\subsection{Experimental Results}

\subsubsection{Recommendation Accuracy Metrics}
\label{subsubsec:accuracy_results}

Training and evaluation were repeated across five data versions generated using different random seeds. 
Each training run also used a separate random seed.

Table~\ref{tab:overall_performance} reports the mean nDCG and Recall at \(K=20\) and \(K=50\) for the nine recommendation algorithms 
on the Amazon and H\&M test sets. Results are reported at each of the five AIU levels. 
At each level, the best-performing model is shown in bold and the second-best is underlined. 
To assess whether performance differences between algorithms are statistically significant, 
we conducted paired \(t\)-tests across experimental repetitions for each pair of models and applied the Holm correction for multiple comparisons. 
The dagger symbol (\(\dagger\)) marks models whose performance was not significantly different from that of the top-ranked model (\(p \geq 0.05\)). 
The complete test results for all 36 model pairs are available on GitHub 
\footnote{\url{https://github.com/phuonggiant161/recsys-pipeline/blob/main/docs/paired_ttest_results.xlsx}}.

\begin{figure}[htbp]
    \centering
    \includegraphics[width=\linewidth]{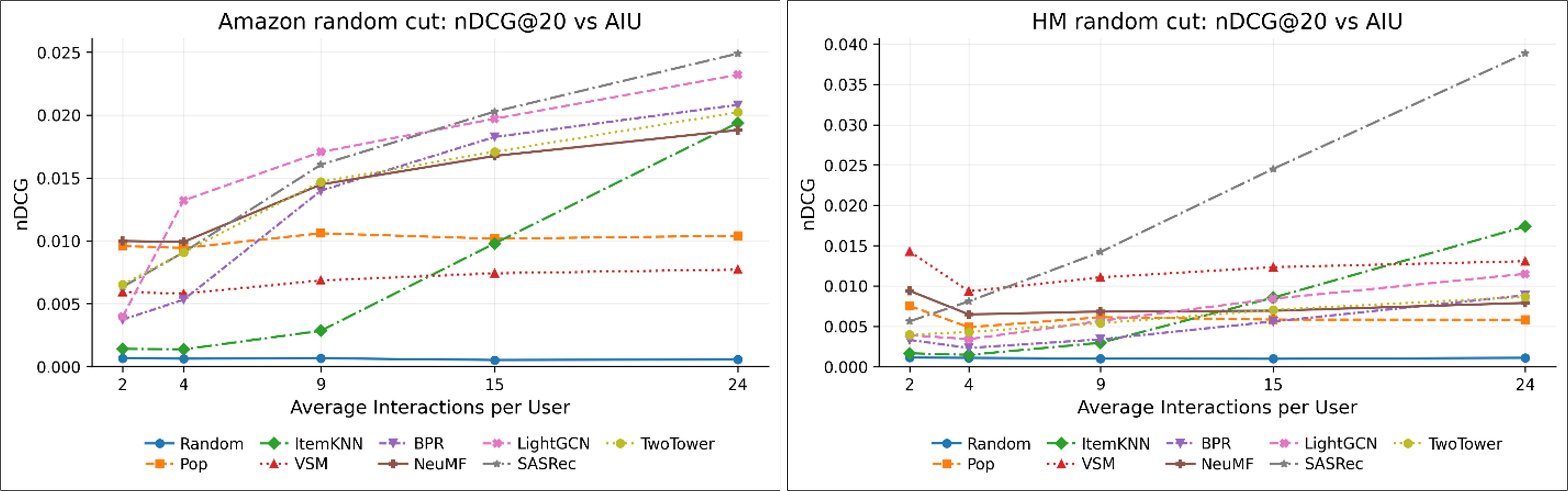}
    \caption{nDCG@20 as a function of the sparsity level, measured by AIU.}
    \label{fig:ndcg_aiu}
\end{figure}

Figure~\ref{fig:ndcg_aiu} shows how nDCG@20 varies with AIU for each dataset.

{
\small
\setlength{\tabcolsep}{2pt}
\renewcommand{\arraystretch}{0.9}

\begin{longtable}{llcccccccc}
\caption{Recommendation performance at different AIU levels for Amazon and H\&M}
\label{tab:overall_performance} \\

\toprule
\multirow{3}{*}{Algorithm}
& \multirow{3}{*}{AIU}
& \multicolumn{4}{c}{Amazon}
& \multicolumn{4}{c}{H\&M} \\
\cmidrule(lr){3-6}
\cmidrule(lr){7-10}
&
& \multicolumn{2}{c}{Top-20}
& \multicolumn{2}{c}{Top-50}
& \multicolumn{2}{c}{Top-20}
& \multicolumn{2}{c}{Top-50} \\
\cmidrule(lr){3-4}
\cmidrule(lr){5-6}
\cmidrule(lr){7-8}
\cmidrule(lr){9-10}
&
& nDCG & Recall & nDCG & Recall
& nDCG & Recall & nDCG & Recall \\
\midrule
\endfirsthead

\multicolumn{10}{c}{\tablename~\thetable{} -- continued from previous page} \\
\toprule
\multirow{3}{*}{Algorithm}
& \multirow{3}{*}{AIU}
& \multicolumn{4}{c}{Amazon}
& \multicolumn{4}{c}{H\&M} \\
\cmidrule(lr){3-6}
\cmidrule(lr){7-10}
&
& \multicolumn{2}{c}{Top-20}
& \multicolumn{2}{c}{Top-50}
& \multicolumn{2}{c}{Top-20}
& \multicolumn{2}{c}{Top-50} \\
\cmidrule(lr){3-4}
\cmidrule(lr){5-6}
\cmidrule(lr){7-8}
\cmidrule(lr){9-10}
&
& nDCG & Recall & nDCG & Recall
& nDCG & Recall & nDCG & Recall \\
\midrule
\endhead

\midrule
\multicolumn{10}{r}{Continued on next page} \\
\endfoot

\bottomrule
\endlastfoot

Random & 2
& 0.0007 & 0.0020 & 0.0012 & 0.0048
& 0.0011 & 0.0031 & 0.0019 & 0.0073 \\
Random & 4
& 0.0006 & 0.0018 & 0.0012 & 0.0046
& 0.0011 & 0.0029 & 0.0020 & 0.0077 \\
Random & 9
& 0.0007 & 0.0019 & 0.0012 & 0.0045
& 0.0010 & 0.0031 & 0.0019 & 0.0076 \\
Random & 15
& 0.0005 & 0.0016 & 0.0011 & 0.0045
& 0.0010 & 0.0028 & 0.0018 & 0.0071 \\
Random & 24
& 0.0006 & 0.0016 & 0.0011 & 0.0043
& 0.0011 & 0.0030 & 0.0020 & 0.0077 \\

MostPop & 2
& \daggercell{\underline{0.0096}} & \daggercell{\underline{0.0262}}
& \textbf{0.0151} & \textbf{0.0543}
& 0.0075 & 0.0187 & 0.0117 & \daggercell{0.0402} \\
MostPop & 4
& 0.0094 & 0.0252 & \underline{0.0153} & \underline{0.0551}
& 0.0049 & 0.0141 & 0.0078 & 0.0287 \\
MostPop & 9
& 0.0106 & 0.0276 & 0.0163 & 0.0565
& 0.0061 & 0.0165 & 0.0087 & 0.0295 \\
MostPop & 15
& 0.0102 & 0.0270 & 0.0162 & 0.0577
& 0.0058 & 0.0156 & 0.0082 & 0.0276 \\
MostPop & 24
& 0.0104 & 0.0273 & 0.0166 & 0.0591
& 0.0058 & 0.0168 & 0.0079 & 0.0277 \\

VSM & 2
& 0.0059 & 0.0139 & 0.0084 & 0.0263
& \textbf{0.0143} & \textbf{0.0289} & \textbf{0.0176} & \textbf{0.0458} \\
VSM & 4
& 0.0058 & 0.0147 & 0.0086 & 0.0290
& \textbf{0.0093} & \textbf{0.0223}
& \daggercell{\underline{0.0120}} & \underline{0.0360} \\
VSM & 9
& 0.0069 & 0.0181 & 0.0103 & 0.0355
& \underline{0.0111} & \underline{0.0286}
& \underline{0.0151} & \underline{0.0488} \\
VSM & 15
& 0.0074 & 0.0196 & 0.0113 & 0.0391
& \underline{0.0123} & \underline{0.0322}
& \underline{0.0182} & \underline{0.0620} \\
VSM & 24
& 0.0077 & 0.0200 & 0.0119 & 0.0413
& 0.0131 & 0.0348 & 0.0206 & \underline{0.0731} \\

ItemKNN & 2
& 0.0014 & 0.0041 & 0.0025 & 0.0097
& 0.0017 & 0.0049 & 0.0031 & 0.0123 \\
ItemKNN & 4
& 0.0014 & 0.0039 & 0.0025 & 0.0097
& 0.0015 & 0.0040 & 0.0026 & 0.0097 \\
ItemKNN & 9
& 0.0029 & 0.0074 & 0.0045 & 0.0157
& 0.0030 & 0.0074 & 0.0044 & 0.0147 \\
ItemKNN & 15
& 0.0098 & 0.0235 & 0.0134 & 0.0416
& 0.0086 & 0.0199 & 0.0113 & 0.0341 \\
ItemKNN & 24
& 0.0194 & 0.0458 & 0.0260 & 0.0794
& \underline{0.0174} & \underline{0.0408}
& \underline{0.0227} & 0.0677 \\

BPR & 2
& 0.0037 & 0.0093 & 0.0054 & 0.0180
& 0.0033 & 0.0087 & 0.0050 & 0.0175 \\
BPR & 4
& 0.0053 & 0.0136 & 0.0076 & 0.0253
& 0.0023 & 0.0063 & 0.0037 & 0.0132 \\
BPR & 9
& 0.0140 & 0.0346 & 0.0199 & 0.0645
& 0.0034 & 0.0086 & 0.0052 & 0.0176 \\
BPR & 15
& 0.0183 & 0.0445 & 0.0256 & 0.0817
& 0.0056 & 0.0141 & 0.0084 & 0.0282 \\
BPR & 24
& 0.0208 & 0.0509 & 0.0286 & 0.0905
& 0.0088 & 0.0220 & 0.0130 & 0.0431 \\

NeuMF & 2
& \textbf{0.0100} & \textbf{0.0269}
& \daggercell{\underline{0.0151}} & \daggercell{\underline{0.0527}}
& \underline{0.0094} & \daggercell{\underline{0.0233}}
& \underline{0.0135} & \daggercell{\underline{0.0444}} \\
NeuMF & 4
& \underline{0.0099} & \underline{0.0269} & 0.0150 & 0.0530
& \daggercell{0.0065} & \daggercell{0.0157} & 0.0087 & 0.0270 \\
NeuMF & 9
& 0.0145 & 0.0375 & 0.0209 & 0.0703
& 0.0068 & 0.0170 & 0.0091 & 0.0289 \\
NeuMF & 15
& 0.0168 & 0.0421 & 0.0243 & 0.0803
& 0.0069 & 0.0172 & 0.0095 & 0.0304 \\
NeuMF & 24
& 0.0188 & 0.0468 & 0.0270 & 0.0883
& 0.0079 & 0.0203 & 0.0118 & 0.0400 \\

LightGCN & 2
& 0.0040 & 0.0104 & 0.0062 & 0.0219
& 0.0039 & 0.0106 & 0.0062 & 0.0223 \\
LightGCN & 4
& \textbf{0.0132} & \textbf{0.0334}
& \textbf{0.0191} & \textbf{0.0632}
& 0.0034 & 0.0087 & 0.0051 & 0.0172 \\
LightGCN & 9
& \textbf{0.0171} & \textbf{0.0429}
& \textbf{0.0242} & \daggercell{\underline{0.0789}}
& 0.0057 & 0.0153 & 0.0086 & 0.0305 \\
LightGCN & 15
& \daggercell{\underline{0.0197}} & \daggercell{\underline{0.0483}}
& \daggercell{\underline{0.0276}} & \underline{0.0885}
& 0.0084 & 0.0213 & 0.0126 & 0.0423 \\
LightGCN & 24
& \daggercell{\underline{0.0232}} & \underline{0.0561}
& \underline{0.0316} & \underline{0.0987}
& 0.0115 & 0.0290 & 0.0171 & 0.0572 \\

SASRec & 2
& 0.0063 & 0.0176 & 0.0104 & 0.0381
& 0.0056 & 0.0157 & 0.0090 & 0.0327 \\
SASRec & 4
& 0.0091 & 0.0254 & 0.0143 & 0.0516
& \underline{0.0081} & \daggercell{\underline{0.0221}}
& \textbf{0.0124} & \textbf{0.0438} \\
SASRec & 9
& \daggercell{\underline{0.0161}} & \daggercell{\underline{0.0418}}
& \daggercell{\underline{0.0236}} & \textbf{0.0798}
& \textbf{0.0142} & \textbf{0.0372} & \textbf{0.0218} & \textbf{0.0760} \\
SASRec & 15
& \textbf{0.0203} & \textbf{0.0523} & \textbf{0.0289} & \textbf{0.0964}
& \textbf{0.0245} & \textbf{0.0641} & \textbf{0.0351} & \textbf{0.1179} \\
SASRec & 24
& \textbf{0.0249} & \textbf{0.0666} & \textbf{0.0354} & \textbf{0.1199}
& \textbf{0.0388} & \textbf{0.0986} & \textbf{0.0525} & \textbf{0.1677} \\

Two-Tower & 2
& 0.0065 & 0.0178 & \daggercell{0.0104} & \daggercell{0.0374}
& 0.0039 & 0.0093 & 0.0054 & 0.0165 \\
Two-Tower & 4
& 0.0091 & 0.0251 & 0.0147 & 0.0539
& \daggercell{0.0043} & \daggercell{0.0109}
& \daggercell{0.0066} & 0.0227 \\
Two-Tower & 9
& 0.0147 & 0.0379 & 0.0215 & 0.0726
& 0.0054 & 0.0145 & 0.0085 & 0.0303 \\
Two-Tower & 15
& 0.0171 & 0.0422 & 0.0245 & 0.0802
& 0.0070 & 0.0185 & 0.0108 & 0.0377 \\
Two-Tower & 24
& 0.0202 & 0.0491 & 0.0283 & 0.0902
& 0.0087 & 0.0226 & 0.0135 & 0.0474 \\

\end{longtable}
}

While Table~\ref{tab:overall_performance} reports performance averaged across users and the full item set, 
Tables~\ref{tab:amazon_group_ndcg20} and~\ref{tab:hm_group_ndcg20} report nDCG@20 separately for user-activity and item-popularity groups for Amazon and H\&M, 
respectively. 
Users are grouped by the number of training interactions 
(\(U_1\), \(U_{2\text{--}5}\), \(U_{6\text{--}10}\), \(U_{11\text{--}20}\), and \(U_{21+}\));
 items are grouped by their popularity in the training data 
 (\(\mathrm{Pop}_1\), \(\mathrm{Pop}_{2\text{--}5}\), \(\mathrm{Pop}_{6\text{--}10}\), \(\mathrm{Pop}_{11\text{--}20}\), and \(\mathrm{Pop}_{21+}\)). 
 For each group, performance is also reported for each algorithm and AIU level. 
Groups marked N/A contain too few interactions--less than \(0.5\%\) of all test interactions--to support a reliable evaluation.
{
\footnotesize
\setlength{\tabcolsep}{1.5pt}
\renewcommand{\arraystretch}{0.9}

\begin{longtable}{llcccccccccc}
\caption{nDCG@20 by user group and item group for Amazon}
\label{tab:amazon_group_ndcg20} \\

\toprule
\multirow{2}{*}{Algorithm}
& \multirow{2}{*}{AIU}
& \multicolumn{5}{c}{User groups}
& \multicolumn{5}{c}{Item groups} \\
\cmidrule(lr){3-7}
\cmidrule(lr){8-12}
&
& $U_1$
& $U_{2\text{--}5}$
& $U_{6\text{--}10}$
& $U_{11\text{--}20}$
& $U_{21+}$
& $\mathrm{Pop}_1$
& $\mathrm{Pop}_{2\text{--}5}$
& $\mathrm{Pop}_{6\text{--}10}$
& $\mathrm{Pop}_{11\text{--}20}$
& $\mathrm{Pop}_{21+}$ \\
\midrule
\endfirsthead

\multicolumn{12}{c}{\tablename~\thetable{} -- continued from previous page} \\
\toprule
\multirow{2}{*}{Algorithm}
& \multirow{2}{*}{AIU}
& \multicolumn{5}{c}{User groups}
& \multicolumn{5}{c}{Item groups} \\
\cmidrule(lr){3-7}
\cmidrule(lr){8-12}
&
& $U_1$
& $U_{2\text{--}5}$
& $U_{6\text{--}10}$
& $U_{11\text{--}20}$
& $U_{21+}$
& $\mathrm{Pop}_1$
& $\mathrm{Pop}_{2\text{--}5}$
& $\mathrm{Pop}_{6\text{--}10}$
& $\mathrm{Pop}_{11\text{--}20}$
& $\mathrm{Pop}_{21+}$ \\
\midrule
\endhead

\midrule
\multicolumn{12}{r}{Continued on next page} \\
\endfoot

\bottomrule
\endlastfoot

Random & 2
& 0.0007 & 0.0007 & \daggercell{0.0005} & N/A & N/A
& 0.0006 & 0.0007 & 0.0006 & \daggercell{0.0010} & 0.0005 \\
Random & 4
& 0.0005 & 0.0007 & 0.0007 & 0.0006 & \daggercell{0.0000}
& \daggercell{0.0007} & 0.0006 & 0.0005 & 0.0006 & 0.0008 \\
Random & 9
& \daggercell{0.0000} & 0.0007 & 0.0007 & 0.0006 & 0.0010
& N/A & 0.0010 & 0.0005 & 0.0008 & 0.0006 \\
Random & 15
& N/A & \daggercell{0.0009} & 0.0006 & 0.0005 & 0.0003
& N/A & \daggercell{0.0003} & 0.0008 & 0.0005 & 0.0005 \\
Random & 24
& N/A & N/A & N/A & 0.0006 & 0.0005
& N/A & N/A & \daggercell{0.0004} & 0.0007 & 0.0005 \\

MostPop & 2
& \daggercell{\underline{0.0101}} & \daggercell{\underline{0.0091}} & \textbf{0.0066} & N/A & N/A
& 0.0000 & 0.0000 & 0.0000 & \daggercell{0.0038} & \daggercell{\underline{0.1731}} \\
MostPop & 4
& \daggercell{0.0091} & 0.0096 & 0.0100 & \daggercell{0.0070} & \daggercell{0.0019}
& \daggercell{0.0000} & 0.0000 & 0.0000 & 0.0000 & 0.0494 \\
MostPop & 9
& \daggercell{0.0075} & 0.0112 & 0.0105 & \daggercell{0.0110} & 0.0076
& N/A & 0.0000 & 0.0000 & 0.0000 & 0.0257 \\
MostPop & 15
& N/A & \daggercell{0.0106} & 0.0109 & 0.0097 & 0.0097
& N/A & \daggercell{0.0000} & 0.0000 & 0.0000 & 0.0173 \\
MostPop & 24
& N/A & N/A & N/A & 0.0101 & 0.0108
& N/A & N/A & \daggercell{0.0000} & 0.0000 & 0.0137 \\

VSM & 2
& 0.0063 & 0.0055 & \daggercell{0.0044} & N/A & N/A
& \textbf{0.0059} & \textbf{0.0058} & \textbf{0.0063} & \daggercell{0.0064} & 0.0055 \\
VSM & 4
& 0.0051 & 0.0060 & 0.0061 & \daggercell{0.0052} & \daggercell{0.0037}
& \textbf{0.0057} & \textbf{0.0055} & \textbf{0.0059} & \daggercell{\underline{0.0062}} & 0.0060 \\
VSM & 9
& \daggercell{0.0034} & 0.0068 & 0.0072 & 0.0064 & 0.0058
& N/A & \daggercell{\underline{0.0056}} & \textbf{0.0062} & \textbf{0.0067} & 0.0077 \\
VSM & 15
& N/A & \daggercell{0.0060} & 0.0080 & 0.0075 & 0.0060
& N/A & \daggercell{\underline{0.0041}} & \daggercell{\underline{0.0063}} & \textbf{0.0074} & 0.0077 \\
VSM & 24
& N/A & N/A & N/A & 0.0090 & 0.0055
& N/A & N/A & \daggercell{0.0014} & \daggercell{\underline{0.0069}} & 0.0081 \\

ItemKNN & 2
& 0.0015 & 0.0014 & \daggercell{0.0007} & N/A & N/A
& \underline{0.0008} & \underline{0.0011} & \daggercell{0.0020} & \daggercell{0.0019} & 0.0043 \\
ItemKNN & 4
& 0.0013 & 0.0013 & 0.0017 & 0.0017 & \daggercell{0.0054}
& \daggercell{\underline{0.0043}} & \underline{0.0022} & 0.0010 & 0.0006 & 0.0003 \\
ItemKNN & 9
& \daggercell{0.0019} & 0.0024 & 0.0029 & 0.0032 & 0.0040
& N/A & \textbf{0.0078} & \underline{0.0032} & \underline{0.0019} & 0.0017 \\
ItemKNN & 15
& N/A & \daggercell{0.0052} & 0.0093 & 0.0096 & 0.0120
& N/A & \textbf{0.0138} & \textbf{0.0067} & \daggercell{\underline{0.0056}} & 0.0123 \\
ItemKNN & 24
& N/A & N/A & N/A & 0.0197 & 0.0189
& N/A & N/A & \daggercell{\underline{0.0152}} & \daggercell{0.0053} & 0.0237 \\

BPR & 2
& 0.0040 & 0.0034 & \daggercell{0.0041} & N/A & N/A
& 0.0001 & 0.0003 & \daggercell{0.0033} & \daggercell{\underline{0.0122}} & 0.0333 \\
BPR & 4
& 0.0047 & 0.0050 & 0.0067 & \daggercell{0.0079} & \daggercell{\underline{0.0081}}
& \daggercell{0.0000} & 0.0002 & \daggercell{0.0012} & \daggercell{0.0050} & 0.0215 \\
BPR & 9
& \daggercell{0.0096} & 0.0139 & 0.0137 & \daggercell{0.0152} & \daggercell{0.0128}
& N/A & 0.0001 & 0.0001 & 0.0010 & 0.0333 \\
BPR & 15
& N/A & \daggercell{0.0192} & \daggercell{0.0190} & \daggercell{0.0179} & 0.0176
& N/A & \daggercell{0.0000} & 0.0000 & 0.0003 & \daggercell{0.0309} \\
BPR & 24
& N/A & N/A & N/A & \daggercell{0.0214} & 0.0199
& N/A & N/A & \daggercell{0.0003} & 0.0010 & \daggercell{0.0270} \\

NeuMF & 2
& \textbf{0.0103} & \textbf{0.0098} & \daggercell{\underline{0.0064}} & N/A & N/A
& 0.0000 & 0.0000 & 0.0000 & \daggercell{0.0032} & \textbf{0.1822} \\
NeuMF & 4
& \daggercell{0.0092} & \underline{0.0102} & \underline{0.0106} & \daggercell{0.0076} & \daggercell{0.0019}
& \daggercell{0.0000} & 0.0001 & 0.0002 & 0.0000 & \underline{0.0516} \\
NeuMF & 9
& \daggercell{0.0118} & 0.0148 & \daggercell{0.0147} & \daggercell{0.0143} & \daggercell{0.0120}
& N/A & 0.0004 & 0.0006 & 0.0011 & 0.0341 \\
NeuMF & 15
& N/A & \daggercell{0.0192} & 0.0181 & \daggercell{0.0159} & 0.0157
& N/A & \daggercell{0.0000} & 0.0004 & 0.0007 & 0.0281 \\
NeuMF & 24
& N/A & N/A & N/A & 0.0190 & 0.0185
& N/A & N/A & \daggercell{0.0008} & 0.0005 & 0.0245 \\

LightGCN & 2
& 0.0042 & 0.0037 & \daggercell{0.0027} & N/A & N/A
& 0.0003 & 0.0009 & \daggercell{0.0037} & \daggercell{0.0107} & 0.0336 \\
LightGCN & 4
& \textbf{0.0114} & \textbf{0.0131} & \textbf{0.0154} & \textbf{0.0157} & \textbf{0.0090}
& \daggercell{0.0000} & 0.0000 & 0.0013 & \textbf{0.0074} & \textbf{0.0609} \\
LightGCN & 9
& \daggercell{\underline{0.0139}} & \daggercell{\underline{0.0169}} & \textbf{0.0174} & \textbf{0.0168} & \textbf{0.0162}
& N/A & 0.0001 & 0.0002 & 0.0015 & \textbf{0.0404} \\
LightGCN & 15
& N/A & \textbf{0.0241} & \daggercell{\underline{0.0207}} & \textbf{0.0190} & \daggercell{\underline{0.0188}}
& N/A & \daggercell{0.0000} & 0.0002 & 0.0009 & \daggercell{\underline{0.0331}} \\
LightGCN & 24
& N/A & N/A & N/A & \daggercell{\underline{0.0235}} & \daggercell{\underline{0.0228}}
& N/A & N/A & \daggercell{0.0008} & 0.0009 & \textbf{0.0302} \\

SASRec & 2
& 0.0072 & 0.0051 & \daggercell{0.0035} & N/A & N/A
& 0.0005 & 0.0002 & 0.0003 & \daggercell{0.0041} & 0.1067 \\
SASRec & 4
& \daggercell{\underline{0.0094}} & 0.0089 & 0.0097 & \daggercell{\underline{0.0116}} & \daggercell{0.0051}
& \daggercell{0.0003} & 0.0003 & \daggercell{\underline{0.0018}} & \daggercell{0.0051} & 0.0404 \\
SASRec & 9
& \textbf{0.0151} & \textbf{0.0170} & \daggercell{\underline{0.0158}} & \daggercell{\underline{0.0155}} & \daggercell{\underline{0.0154}}
& N/A & 0.0000 & 0.0001 & 0.0013 & \daggercell{\underline{0.0381}} \\
SASRec & 15
& N/A & \daggercell{\underline{0.0200}} & \textbf{0.0215} & \daggercell{\underline{0.0189}} & \textbf{0.0216}
& N/A & \daggercell{0.0000} & 0.0003 & 0.0022 & \textbf{0.0334} \\
SASRec & 24
& N/A & N/A & N/A & \textbf{0.0248} & \textbf{0.0251}
& N/A & N/A & \textbf{0.0312} & \textbf{0.0076} & \daggercell{\underline{0.0299}} \\

Two-Tower & 2
& 0.0067 & \daggercell{0.0064} & \daggercell{0.0033} & N/A & N/A
& 0.0000 & 0.0001 & \daggercell{\underline{0.0041}} & \textbf{0.0221} & 0.0667 \\
Two-Tower & 4
& \daggercell{0.0081} & 0.0094 & 0.0098 & \daggercell{0.0065} & \daggercell{0.0049}
& \daggercell{0.0000} & 0.0001 & \daggercell{0.0009} & \daggercell{0.0055} & 0.0414 \\
Two-Tower & 9
& \daggercell{0.0099} & 0.0149 & \daggercell{0.0149} & \daggercell{0.0144} & \daggercell{0.0132}
& N/A & 0.0000 & 0.0002 & 0.0013 & 0.0348 \\
Two-Tower & 15
& N/A & \daggercell{0.0181} & \daggercell{0.0183} & \daggercell{0.0161} & 0.0170
& N/A & \daggercell{0.0005} & 0.0005 & 0.0011 & 0.0284 \\
Two-Tower & 24
& N/A & N/A & N/A & 0.0204 & 0.0199
& N/A & N/A & \daggercell{0.0045} & 0.0010 & 0.0262 \\

\end{longtable}
}

{
\footnotesize
\setlength{\tabcolsep}{1.5pt}
\renewcommand{\arraystretch}{0.9}

\begin{longtable}{llcccccccccc}
\caption{nDCG@20 by user group and item group for H\&M}
\label{tab:hm_group_ndcg20} \\

\toprule
\multirow{2}{*}{Algorithm}
& \multirow{2}{*}{AIU}
& \multicolumn{5}{c}{User groups}
& \multicolumn{5}{c}{Item groups} \\
\cmidrule(lr){3-7}
\cmidrule(lr){8-12}
&
& $U_1$
& $U_{2\text{--}5}$
& $U_{6\text{--}10}$
& $U_{11\text{--}20}$
& $U_{21+}$
& $\mathrm{Pop}_1$
& $\mathrm{Pop}_{2\text{--}5}$
& $\mathrm{Pop}_{6\text{--}10}$
& $\mathrm{Pop}_{11\text{--}20}$
& $\mathrm{Pop}_{21+}$ \\
\midrule
\endfirsthead

\multicolumn{12}{c}{\tablename~\thetable{} -- continued from previous page} \\
\toprule
\multirow{2}{*}{Algorithm}
& \multirow{2}{*}{AIU}
& \multicolumn{5}{c}{User groups}
& \multicolumn{5}{c}{Item groups} \\
\cmidrule(lr){3-7}
\cmidrule(lr){8-12}
&
& $U_1$
& $U_{2\text{--}5}$
& $U_{6\text{--}10}$
& $U_{11\text{--}20}$
& $U_{21+}$
& $\mathrm{Pop}_1$
& $\mathrm{Pop}_{2\text{--}5}$
& $\mathrm{Pop}_{6\text{--}10}$
& $\mathrm{Pop}_{11\text{--}20}$
& $\mathrm{Pop}_{21+}$ \\
\midrule
\endhead

\midrule
\multicolumn{12}{r}{Continued on next page} \\
\endfoot

\bottomrule
\endlastfoot

Random & 2
& 0.0011 & 0.0012 & \daggercell{0.0007} & N/A & N/A
& 0.0009 & 0.0012 & 0.0011 & \daggercell{0.0013} & 0.0014 \\
Random & 4
& 0.0012 & 0.0011 & 0.0011 & \daggercell{0.0008} & N/A
& \daggercell{0.0010} & 0.0010 & 0.0011 & 0.0014 & 0.0008 \\
Random & 9
& N/A & 0.0007 & 0.0010 & 0.0012 & \daggercell{0.0011}
& N/A & 0.0006 & 0.0010 & 0.0010 & 0.0011 \\
Random & 15
& N/A & 0.0007 & 0.0011 & 0.0010 & 0.0008
& N/A & \daggercell{0.0005} & 0.0007 & 0.0010 & 0.0010 \\
Random & 24
& N/A & N/A & N/A & 0.0012 & 0.0010
& N/A & N/A & \daggercell{0.0003} & \daggercell{0.0014} & 0.0010 \\

MostPop & 2
& 0.0079 & \daggercell{\underline{0.0071}} & \daggercell{\underline{0.0063}} & N/A & N/A
& 0.0000 & 0.0000 & 0.0000 & \textbf{0.0439} & \daggercell{\underline{0.2800}} \\
MostPop & 4
& 0.0048 & 0.0050 & 0.0045 & \daggercell{0.0041} & N/A
& 0.0000 & 0.0000 & 0.0000 & 0.0000 & \daggercell{0.0553} \\
MostPop & 9
& N/A & 0.0062 & 0.0063 & 0.0058 & \daggercell{0.0049}
& N/A & 0.0000 & 0.0000 & 0.0000 & 0.0172 \\
MostPop & 15
& N/A & 0.0034 & 0.0060 & 0.0061 & 0.0043
& N/A & \daggercell{0.0000} & 0.0000 & 0.0000 & 0.0094 \\
MostPop & 24
& N/A & N/A & N/A & 0.0057 & 0.0059
& N/A & N/A & \daggercell{0.0000} & \daggercell{0.0000} & 0.0069 \\

VSM & 2
& \textbf{0.0194} & \daggercell{0.0069} & \daggercell{0.0027} & N/A & N/A
& \textbf{0.0134} & \textbf{0.0134} & \textbf{0.0163} & \daggercell{0.0164} & 0.0118 \\
VSM & 4
& \textbf{0.0134} & \textbf{0.0086} & \textbf{0.0095} & \textbf{0.0067} & N/A
& \textbf{0.0055} & \textbf{0.0076} & \textbf{0.0091} & \textbf{0.0123} & 0.0123 \\
VSM & 9
& N/A & \daggercell{\underline{0.0111}} & \underline{0.0113} & \daggercell{\underline{0.0106}} & \textbf{0.0101}
& N/A & \daggercell{\underline{0.0069}} & \textbf{0.0086} & \textbf{0.0109} & 0.0139 \\
VSM & 15
& N/A & \daggercell{\underline{0.0147}} & \underline{0.0130} & \underline{0.0124} & \underline{0.0110}
& N/A & \daggercell{\underline{0.0051}} & \textbf{0.0085} & \textbf{0.0104} & \underline{0.0139} \\
VSM & 24
& N/A & N/A & N/A & 0.0141 & 0.0123
& N/A & N/A & \daggercell{0.0051} & \daggercell{\underline{0.0095}} & 0.0138 \\

ItemKNN & 2
& 0.0018 & 0.0015 & \daggercell{0.0009} & N/A & N/A
& \underline{0.0014} & 0.0012 & 0.0018 & \daggercell{0.0043} & 0.0032 \\
ItemKNN & 4
& 0.0019 & 0.0014 & 0.0012 & \daggercell{0.0022} & N/A
& \daggercell{\underline{0.0025}} & \underline{0.0027} & 0.0009 & 0.0005 & 0.0003 \\
ItemKNN & 9
& N/A & 0.0033 & 0.0030 & 0.0027 & \daggercell{0.0037}
& N/A & \textbf{0.0093} & \underline{0.0030} & \underline{0.0021} & 0.0021 \\
ItemKNN & 15
& N/A & \daggercell{0.0085} & 0.0095 & 0.0086 & 0.0068
& N/A & \textbf{0.0112} & \daggercell{\underline{0.0078}} & 0.0062 & 0.0096 \\
ItemKNN & 24
& N/A & N/A & N/A & \underline{0.0191} & \underline{0.0162}
& N/A & N/A & \daggercell{\underline{0.0055}} & \daggercell{0.0076} & \underline{0.0193} \\

BPR & 2
& 0.0036 & 0.0029 & \daggercell{0.0027} & N/A & N/A
& 0.0002 & 0.0008 & 0.0045 & \daggercell{0.0168} & 0.0316 \\
BPR & 4
& 0.0017 & 0.0025 & 0.0022 & \daggercell{0.0019} & N/A
& 0.0000 & 0.0001 & 0.0004 & 0.0035 & 0.0164 \\
BPR & 9
& N/A & 0.0034 & 0.0035 & 0.0031 & \daggercell{0.0042}
& N/A & 0.0000 & 0.0000 & 0.0004 & 0.0092 \\
BPR & 15
& N/A & \daggercell{0.0041} & 0.0057 & 0.0057 & 0.0049
& N/A & \daggercell{0.0000} & 0.0001 & 0.0000 & 0.0089 \\
BPR & 24
& N/A & N/A & N/A & 0.0093 & 0.0085
& N/A & N/A & \daggercell{0.0000} & \daggercell{0.0001} & 0.0105 \\

NeuMF & 2
& \underline{0.0098} & \textbf{0.0088} & \textbf{0.0087} & N/A & N/A
& 0.0000 & 0.0000 & 0.0000 & \daggercell{\underline{0.0346}} & \textbf{0.4737} \\
NeuMF & 4
& 0.0064 & \daggercell{0.0065} & \daggercell{0.0065} & \daggercell{0.0051} & N/A
& 0.0000 & 0.0000 & 0.0000 & 0.0000 & \textbf{0.0732} \\
NeuMF & 9
& N/A & 0.0069 & 0.0071 & 0.0061 & \daggercell{0.0072}
& N/A & 0.0000 & 0.0000 & 0.0000 & \underline{0.0191} \\
NeuMF & 15
& N/A & \daggercell{0.0051} & 0.0071 & 0.0070 & 0.0062
& N/A & \daggercell{0.0000} & 0.0000 & 0.0001 & 0.0111 \\
NeuMF & 24
& N/A & N/A & N/A & 0.0086 & 0.0074
& N/A & N/A & \daggercell{0.0000} & \daggercell{0.0000} & 0.0094 \\

LightGCN & 2
& 0.0040 & 0.0038 & \daggercell{0.0037} & N/A & N/A
& 0.0007 & \underline{0.0014} & \underline{0.0058} & \daggercell{0.0164} & 0.0305 \\
LightGCN & 4
& 0.0036 & 0.0032 & 0.0039 & \daggercell{0.0022} & N/A
& 0.0002 & 0.0005 & 0.0010 & 0.0031 & 0.0256 \\
LightGCN & 9
& N/A & 0.0051 & 0.0058 & 0.0060 & \daggercell{0.0059}
& N/A & 0.0002 & 0.0001 & 0.0005 & 0.0153 \\
LightGCN & 15
& N/A & \daggercell{0.0070} & 0.0076 & 0.0089 & 0.0074
& N/A & \daggercell{0.0000} & 0.0000 & 0.0005 & 0.0133 \\
LightGCN & 24
& N/A & N/A & N/A & 0.0121 & 0.0111
& N/A & N/A & \daggercell{0.0000} & \daggercell{0.0005} & 0.0136 \\

SASRec & 2
& 0.0062 & 0.0049 & \daggercell{0.0029} & N/A & N/A
& 0.0008 & 0.0003 & 0.0013 & \daggercell{0.0285} & 0.2010 \\
SASRec & 4
& \daggercell{\underline{0.0078}} & \daggercell{\underline{0.0084}} & \underline{0.0074} & \daggercell{\underline{0.0056}} & N/A
& \daggercell{0.0006} & 0.0010 & \underline{0.0020} & \daggercell{\underline{0.0099}} & \daggercell{\underline{0.0577}} \\
SASRec & 9
& N/A & \textbf{0.0140} & \textbf{0.0148} & \textbf{0.0133} & \daggercell{\underline{0.0088}}
& N/A & 0.0001 & 0.0000 & 0.0011 & \textbf{0.0388} \\
SASRec & 15
& N/A & \textbf{0.0219} & \textbf{0.0255} & \textbf{0.0244} & \textbf{0.0236}
& N/A & \daggercell{0.0004} & \daggercell{0.0035} & \daggercell{\underline{0.0071}} & \textbf{0.0356} \\
SASRec & 24
& N/A & N/A & N/A & \textbf{0.0393} & \textbf{0.0386}
& N/A & N/A & \textbf{0.0084} & \textbf{0.0116} & \textbf{0.0442} \\

Two-Tower & 2
& 0.0042 & \daggercell{0.0036} & \daggercell{0.0016} & N/A & N/A
& 0.0003 & 0.0012 & 0.0042 & \daggercell{0.0175} & 0.0618 \\
Two-Tower & 4
& 0.0044 & \daggercell{0.0043} & \daggercell{0.0045} & \daggercell{0.0023} & N/A
& 0.0000 & 0.0000 & 0.0000 & 0.0017 & \daggercell{0.0443} \\
Two-Tower & 9
& N/A & 0.0052 & 0.0054 & 0.0057 & \daggercell{0.0042}
& N/A & 0.0000 & 0.0000 & 0.0003 & 0.0148 \\
Two-Tower & 15
& N/A & \daggercell{0.0082} & 0.0060 & 0.0076 & 0.0061
& N/A & \daggercell{0.0000} & 0.0001 & 0.0003 & 0.0111 \\
Two-Tower & 24
& N/A & N/A & N/A & 0.0090 & 0.0084
& N/A & N/A & \daggercell{0.0000} & \daggercell{0.0004} & 0.0102 \\

\end{longtable}
}

\subsubsection{Borda Count Scores}
\label{subsubsec:borda_results}

Using the mean nDCG@20 values in Table~\ref{tab:overall_performance}, we calculate a Borda score for each algorithm at each AIU level. 
At each level, the nine algorithms are ranked separately for each dataset in descending order of nDCG@20 and assigned scores from 8 to 0. 
We then average the scores for each AIU level across Amazon and H\&M, assigning equal weight to the two datasets. 
The resulting scores are shown in Table~\ref{tab:borda_aiu}.

\begin{table}[htbp]
    \centering
    \caption{Aggregated Borda scores of the algorithms at each sparsity level, measured by AIU}
    \label{tab:borda_aiu}
    \begin{tabular}{lccccc}
        \toprule
        Algorithm & AIU 2 & AIU 4 & AIU 9 & AIU 15 & AIU 24 \\
        \midrule
        Random    & 0.0 & 0.0 & 0.0 & 0.0 & 0.0 \\
        MostPop   & \underline{6.5} & 5.5 & 4.0 & 2.5 & 1.5 \\
        VSM       & 6.0 & 5.5 & 4.5 & 4.0 & 3.5 \\
        ItemKNN   & 1.0 & 1.0 & 1.0 & 4.0 & 5.5 \\
        BPR       & 2.0 & 2.0 & 3.0 & 3.5 & 5.0 \\
        NeuMF     & \textbf{7.5} & \textbf{6.5} & 5.5 & 3.5 & 2.5 \\
        LightGCN  & 3.0 & 5.5 & \underline{6.0} & \underline{6.0} & \underline{6.0} \\
        SASRec    & 5.0 & \underline{6.0} & \textbf{7.5} & \textbf{8.0} & \textbf{8.0} \\
        Two-Tower & 5.0 & 4.0 & 4.5 & 4.5 & 4.0 \\
        \bottomrule
    \end{tabular}
\end{table}

For the user- and item-group analyses, we calculate an algorithm's Borda score separately for each valid group, 
excluding groups marked N/A in Tables~\ref{tab:amazon_group_ndcg20} and~\ref{tab:hm_group_ndcg20}. 
Scores are first averaged across AIU levels within each dataset and then averaged across Amazon and H\&M. 
The resulting scores by user group and item group are reported in Tables~\ref{tab:borda_user_item_groups}.

\begin{table}[htbp]
    \centering
    \caption{Borda scores of the algorithms by user and item group}
    \label{tab:borda_user_item_groups}
    \small
    \setlength{\tabcolsep}{3.5pt}
    \begin{tabular}{l*{5}{c}@{\hspace{12pt}}*{5}{c}}
        \toprule
        \multirow{2}{*}{Algorithm}
        & \multicolumn{5}{c}{User groups}
        & \multicolumn{5}{c}{Item groups} \\
        \cmidrule(lr){2-6}
        \cmidrule(lr){7-11}
        & \(U_1\)
        & \(U_{2\text{--}5}\)
        & \(U_{6\text{--}10}\)
        & \(U_{11\text{--}20}\)
        & \(U_{21+}\)
        & \(\mathrm{Pop}_1\)
        & \(\mathrm{Pop}_{2\text{--}5}\)
        & \(\mathrm{Pop}_{6\text{--}10}\)
        & \(\mathrm{Pop}_{11\text{--}20}\)
        & \(\mathrm{Pop}_{21+}\) \\
        \midrule
        Random    & 0.0 & 0.0 & 0.0 & 0.0 & 0.0
                  & 6.0 & 5.4 & 4.2 & 2.5 & 0.2 \\
        MostPop   & 5.2 & 4.6 & 4.9 & 3.0 & 2.0
                  & 1.2 & 0.9 & 0.4 & 1.2 & 4.3 \\
        VSM       & 5.5 & 5.0 & 4.5 & 4.2 & 4.4
                  & \textbf{8.0} & \textbf{7.5} & \textbf{7.4} & \textbf{6.8} & 2.8 \\
        ItemKNN   & 1.2 & 1.6 & 1.8 & 3.0 & 3.9
                  & \underline{7.0} & \underline{7.2} & \underline{5.9} & 4.6 & 1.9 \\
        BPR       & 2.1 & 2.8 & 3.4 & 4.0 & 4.5
                  & 2.1 & 2.9 & 3.0 & 3.4 & 3.6 \\
        NeuMF     & \textbf{6.6} & \underline{6.0} & \underline{5.9} & 4.1 & 3.6
                  & 1.2 & 2.1 & 2.4 & 2.1 & 5.7 \\
        LightGCN  & 4.5 & 5.0 & 5.4 & \underline{6.1} & \underline{6.4}
                  & 3.5 & 3.8 & 4.1 & 4.7 & \underline{5.8} \\
        SASRec    & \underline{6.5} & \textbf{6.4} & \textbf{6.4} & \textbf{7.5} & \textbf{7.3}
                  & 5.0 & 3.4 & 4.8 & \underline{6.1} & \textbf{6.9} \\
        Two-Tower & 4.3 & 4.6 & 3.9 & 4.0 & 3.8
                  & 1.9 & 2.8 & 3.8 & 4.6 & 4.8 \\
        \bottomrule
    \end{tabular}
\end{table}

\subsubsection{Performance Dependence on Item-Interaction Imbalance}
\label{subsubsec:item_imbalance_results}

\begin{figure}[htbp]
    \centering
    \includegraphics[width=\linewidth]{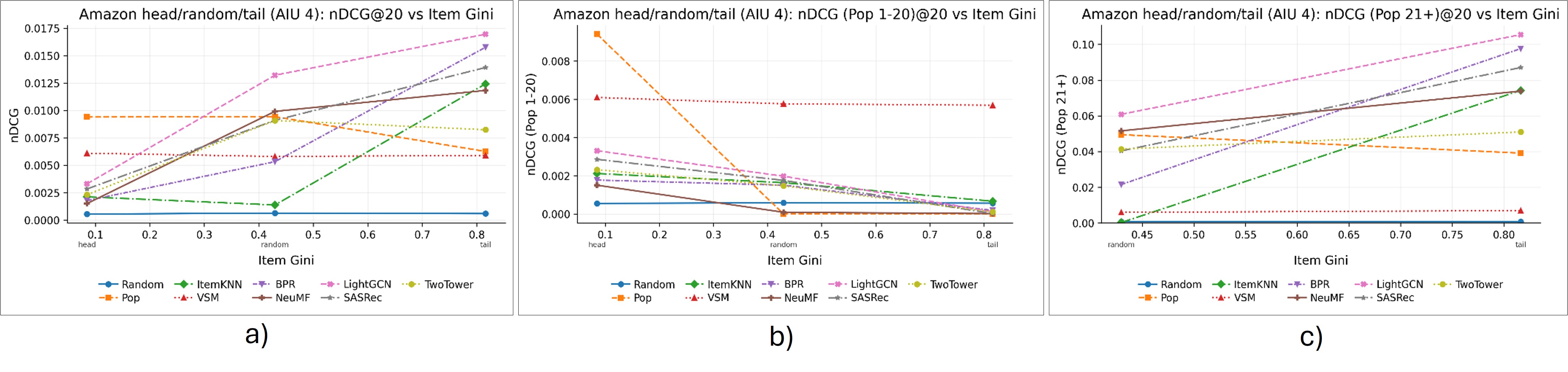}
    \caption{nDCG@20 as a function of the item-interaction imbalance measure Item Gini for Amazon: 
    a) all items; b) \(\mathrm{Pop}_{1\text{--}20}\); c) \(\mathrm{Pop}_{21+}\)}
    \label{fig:gini_amazon}
\end{figure}

\begin{figure}[htbp]
    \centering
    \includegraphics[width=\linewidth]{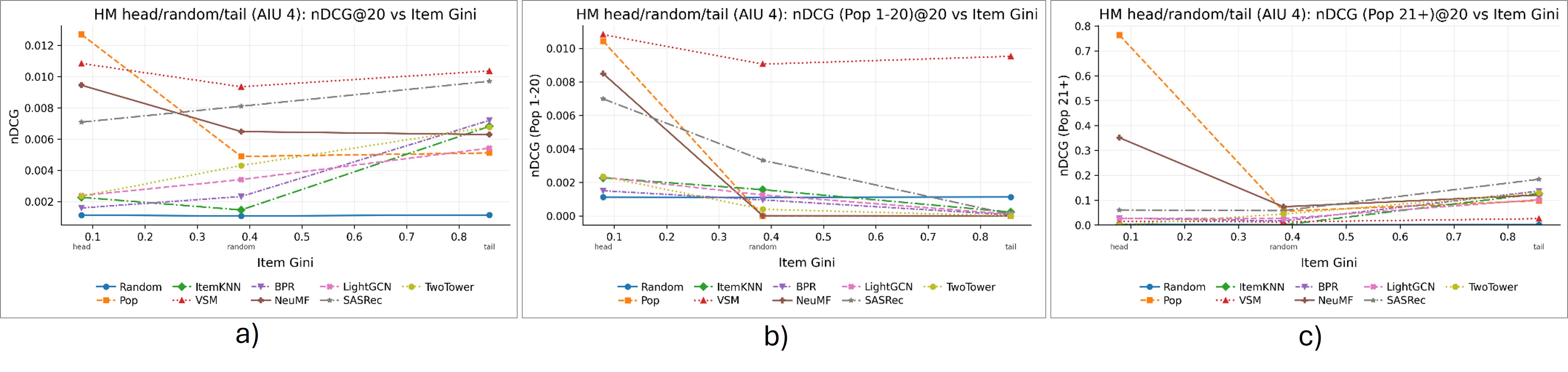}
    \caption{nDCG@20 as a function of the item-interaction imbalance measure Item Gini for H\&M: 
    a) all items; b) \(\mathrm{Pop}_{1\text{--}20}\); c) \(\mathrm{Pop}_{21+}\)}
    \label{fig:gini_hm}
\end{figure}

We examine the relationship between imbalance in the item-interaction distribution and recommendation performance using the Item Gini coefficient. 
Figure~\ref{fig:gini_amazon}a shows the relationship between Item Gini and overall nDCG@20 for each dataset, whereas
Figure~\ref{fig:gini_amazon}b and c present the same relationship for items with at most 20 interactions  (\(\mathrm{Pop}_{1\text{--}20}\))
 and  items with more than 20 interactions (\(\mathrm{Pop}_{21+}\) ) respectively. 
 Similar results are shown in Fig.~\ref{fig:gini_hm} for H\&M.

\subsection{Analysis and Discussion}
\label{subsec:analysis_discussion}

\subsubsection{Effect of Data Sparsity on Algorithm Performance}
\label{subsubsec:sparsity_effect}

Figure~\ref{fig:ndcg_aiu} shows that most algorithms improve as AIU increases, although their gains differ. 
SASRec, LightGCN, ItemKNN, BPR, and Two-Tower benefit most from denser interaction data. 
SASRec shows the largest gain, increasing approximately sevenfold on H\&M between the lowest and highest AIU levels. 
LightGCN also improves substantially, consistent with its ability to use the additional links in the user--item graph. 
ItemKNN and the factorization-based methods BPR and Two-Tower likewise benefit from more interaction and co-occurrence signals.
Two-Tower nevertheless outperforms BPR in some sparse conditions, plausibly because it uses item content.

By contrast, VSM and NeuMF improve less with increasing AIU. At AIU \(=2\), NeuMF achieves the highest nDCG@20 on Amazon, 
while VSM leads on H\&M. VSM's relative strength under sparse conditions is consistent with its use of item-content features. 
NeuMF also performs well at low AIU, although its limited gains at higher levels warrant further investigation. 
On H\&M, VSM and NeuMF decline from AIU \(=2\) to \(4\) and recover only partially. A similar pattern is observed for MostPop.
This pattern may reflect the composition of the retained training interactions, including the protected interactions in \(P\), rather than sparsity alone. 
At the sparsest level, approximately \(70\%\) of the training interactions belong to \(P\), 
which preserves selected interactions close in time to the test interactions. 
For H\&M, these interactions may be especially similar to the test interactions. 
This could benefit VSM and MostPop when a user's available history is very short. As additional interactions are retained, 
the user's history may include items less similar to the test item, potentially weakening VSM's recommendations. 
This explanation is a hypothesis and requires further investigation.

The Borda scores in Table~\ref{tab:borda_aiu} confirm that no algorithm leads at every sparsity level. 
NeuMF, MostPop, and VSM rank strongly under sparse conditions, whereas SASRec and LightGCN become more competitive as AIU increases. 
SASRec remains above average even at low AIU. Its advantage over LightGCN is statistically significant on H\&M, but not on Amazon.

\subsubsection{Performance for Low-Activity Users}
\label{subsubsec:low_activity_users}

As shown in Table~\ref{tab:borda_user_item_groups}, SASRec ranks first in four of the five user-activity groups, 
including groups with short histories. NeuMF leads for \(U_1\), with SASRec and VSM also performing strongly; 
differences among these leading methods are often not statistically significant. LightGCN ranks highly for users with more interactions.

\begin{figure}[htbp]
    \centering
    \includegraphics[width=\linewidth]{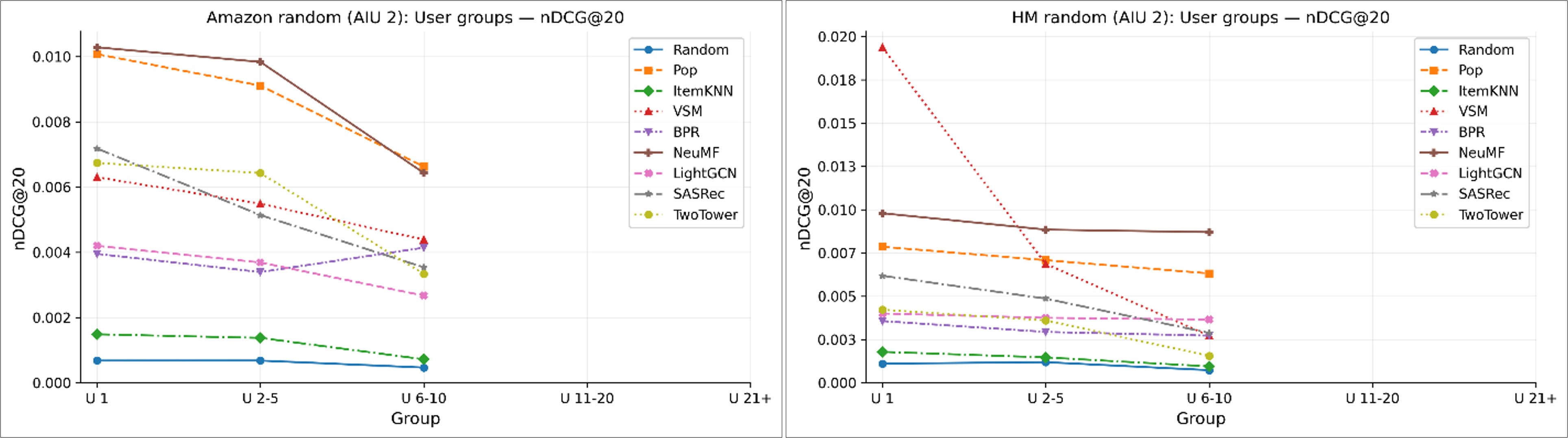}
    \caption{nDCG@20 by user-activity group at AIU \(=2\).}
    \label{fig:user_groups_aiu2}
\end{figure}

At low AIU, performance for users with few interactions is not consistently lower than for more active users. 
For example, Fig.~\ref{fig:user_groups_aiu2} shows that many algorithms perform less well as activity increases from \(U_1\) to higher-activity groups. 
One possible explanation is that less-active users interact more with popular items, which are easier to recommend, 
while more-active users may also interact with niche items. 
This interpretation is consistent with the results for MostPop but requires further investigation. 
These groups represent low-activity users, not true cold-start users with no interaction history.

\subsubsection{Performance for Long-Tail Items}
\label{subsubsec:long_tail_items}

The Borda scores for item groups in Table~\ref{tab:borda_user_item_groups} reveal a marked difference between performance on long-tail and popular items.
VSM ranks first for items with at most 20 training interactions, with ItemKNN generally ranking next. 
For items with more than 20 interactions, SASRec leads, followed by LightGCN and NeuMF. 
Thus, methods that perform well on popular items do not necessarily retain their advantage in the long tail. 
Global models such as SASRec and LightGCN may benefit from the greater availability of interaction signals for frequently observed items, 
while also being more susceptible to popularity effects. 
In contrast, content-based and local similarity methods such as VSM and ItemKNN are more effective for 
items with fewer interaction signals in these experiments.

\begin{figure}[htbp]
    \centering
    \includegraphics[width=\linewidth]{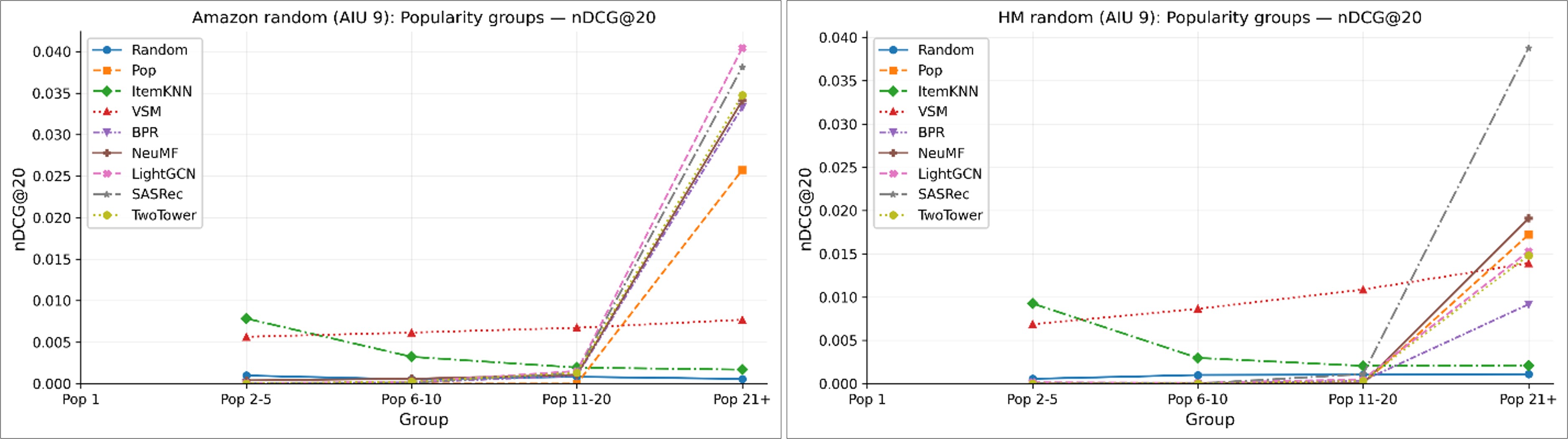}
    \caption{nDCG@20 by item-popularity group at AIU \(=9\).}
    \label{fig:item_groups_aiu9}
\end{figure}

Performance is particularly low for most algorithms on the \(\mathrm{Pop}_1\) and \(\mathrm{Pop}_{2\text{--}5}\) groups, 
sometimes approaching or falling below the random baseline. 
VSM performs relatively well on these groups, while ItemKNN also benefits at higher AIU levels. 
In contrast to the less consistent trends across user groups, nDCG@20 generally increases with item popularity, 
as illustrated in Fig.~\ref{fig:item_groups_aiu9}.

\subsubsection{Effect of Imbalance in the Item-Interaction Distribution}
\label{subsubsec:imbalance_effect}

Figure~\ref{fig:gini_amazon} and  \ref{fig:gini_hm} show that the overall nDCG@20 tends to increase with the Item Gini coefficient for several algorithms, 
including SASRec, LightGCN, BPR, Two-Tower, and ItemKNN, while VSM changes less. 
However, performance by item group reveals opposing trends: as Item Gini increases, 
performance tends to decline for items with at most 20 interactions but rise for items with more than 20 interactions.
Although the latter popular-item group represents only a small fraction of the catalog--approximately \(5\%\) or less--performance on these items 
is sufficiently high to increase the overall metric. 
In other words, the rise in overall performance under a more imbalanced distribution is in fact due to a performance 
``inflation" on a small number of popular items.

\subsubsection{Recommendations for Algorithm Selection by Data Condition}
\label{subsubsec:algorithm_selection}

The results suggest selecting algorithms according to both sparsity and the system's recommendation objectives. 
Under sparse conditions, approximately AIU \(\leq 5\), NeuMF, MostPop, and VSM are among the strongest methods. 
As data become denser, SASRec and LightGCN become more competitive. 
SASRec is a comparatively robust choice across the tested AIU levels: although it does not lead under the sparsest conditions, it remains above average.

If the primary objective is to recommend long-tail items with fewer than 20 training interactions, 
VSM and ItemKNN are promising choices. These results also suggest that systems with varying data conditions or objectives 
may benefit from switching between methods or combining them in a hybrid recommender.

\section{Conclusions and Future Work} \label{sec5}

\subsection{Conclusions}

This paper has studied and compared the performance of recommendation algorithms under data sparsity in e-commerce. 
We built a controlled experimental procedure to evaluate representative algorithms on two e-commerce datasets, Amazon and H\&M. 
By varying the sparsity of the training set across predefined levels while keeping the user set, item set, and test set fixed, 
the study provides empirical evidence on how data sparsity affects recommendation performance.

The main results answer the four research questions posed in Section~\ref{sec1}.

\textbf{RQ1: Effect of sparsity.} 
Most algorithms improve as AIU increases, but by very different amounts. 
NeuMF, MostPop, and VSM are competitive on very sparse data (AIU 2--4) yet improve slowly, 
whereas SASRec and LightGCN benefit most from denser data and are the most accurate from AIU 9 upward. 
SASRec leads on dense data and remains above average on sparse data.

\textbf{RQ2: Users with very short histories.} 
For users with a single training interaction, NeuMF performs best, with SASRec and VSM close behind. 
SASRec ranks first in all groups with higher activity. 
Performance does not always increase with user activity.

\textbf{RQ3: Long-tail items.} 
VSM and ItemKNN perform best on items with at most 20 training interactions, 
while SASRec and LightGCN are stronger on popular items. 
The algorithm with the best overall accuracy is therefore not necessarily the best for the long tail.

\textbf{RQ4: Interaction imbalance.} 
Overall accuracy often rises with the Item Gini coefficient, 
but this reflects ``inflated'' performance on a few popular items, while performance on long-tail items declines.

Overall, no single algorithm is best across all data conditions and objectives. 
Model selection should account for data sparsity, user activity, item popularity, and the system's recommendation goals.

\subsection{Limitations and Future Work}

This study has several limitations. 
First, it covers two e-commerce datasets and seven algorithms, which is insufficient to claim that the conclusions hold for all e-commerce systems; 
moreover, the paired $t$-tests rest on only five repetitions, and the normality of the differences may not hold. 
Second, sparsity is not the only determinant of performance: the same algorithm can behave very differently on H\&M and Amazon at comparable AIU, 
and we did not separate the effects of other data characteristics. 
The imbalance analysis uses only three Item Gini levels, which limits its significance. 
Third, the sparsified datasets do not fully mimic real data. 
The $k$-core filter retains active users and popular items, so after sparsification they are not truly cold-start users or long-tail items, 
and users with no interactions at all were not evaluated. 
The protected set $P$ is necessary for a fair comparison on a shared user and item space, 
but it shapes the data at the sparsest level and may favor models that select items similar to a user's most recent interactions. 
Fourth, hyperparameters were tuned in a limited way, at the highest AIU only, so the results depend on the chosen configurations and implementations. 
Finally, the evaluation is offline and focused on accuracy; computational cost, scalability, response time, 
and the effect of recommendations on user behavior were not considered.

Future work could extend the evaluation to more datasets and methods, 
including approaches that use semantic or auxiliary information to address sparse interactions. 
It could also examine why users with shorter histories sometimes receive more accurate recommendations, including the role of $P$. 
Finally, controlled experiments on factors such as interaction type, item-popularity distribution, and temporal patterns 
could show when sparsity alone cannot explain differences between datasets and support more informed model selection.

\bmhead{Code availability} The code for preprocessing, training, and evaluation is available at \url{https://github.com/phuonggiant161/recsys-pipeline}.

\bmhead{Use of Large Language Models} During the preparation of this work, the authors used Claude (Anthropic) 
to assist with generating code snippets implementing methodologies designed by the authors. 
All AI-generated code was thoroughly reviewed, tested, and validated by the authors, 
who take full responsibility for the software and the final content of the manuscript.

\bibliography{sparsity}

\end{document}